\documentclass{aa}
\usepackage[colorlinks=true,
            linkcolor=blue,
            urlcolor=blue,
            citecolor=blue]{hyperref}
\usepackage{graphicx}
\usepackage{txfonts}
\usepackage{subcaption}
\usepackage{lscape}             % to rotate a single page table, example in appendix.
\usepackage{tabularx}
\usepackage{booktabs}
\usepackage{threeparttable}
\usepackage{placeins}
\usepackage{xcolor}
\usepackage{cleveref}
\usepackage{multirow}
\crefname{figure}{Figure}{Figures}
\crefname{section}{Sec.}{Secs.}
\usepackage{caption}
\newcommand{\anr}[1]{}
\newcommand{\dante}[1]{}
\newcommand{\carlos}[1]{}
\newcommand{\fede}[1]{}

\newcommand{\hmpc}{h^{-1}{\rm Mpc}}

\newcommand{\popcorn}{\texttt{POPCORN}}
\newcommand{\sparkling}{\texttt{SPARKLING}}
\newcommand{\pylians}{\texttt{PYLIANS}}
\newcommand{\zobov}{\texttt{ZOBOV}}
\newcommand{\zobovdelta}{\texttt{ZOBOV}-$\Delta$}
\newcommand{\revolvervoxelvoxel}{\texttt{VOXEL}}
\newcommand{\vide}{\texttt{VIDE}}
\newcommand{\vftk}{\texttt{VFTK}}

\newcommand{\minerva}{\textsc{Minerva}}

\newcommand{\rdelta}{\ensuremath{R_{\rm \Delta}}}
\newcommand{\rv}{\ensuremath{R_{\rm V}}}

\newcommand{\dthr}{\ensuremath{\Delta_{\rm thrs}}}

\newcommand{\denv}{\texttt{$\Delta_{\rm env}$}}

\newcommand{\viv}{\textit{void-in-void}}
\newcommand{\vic}{\textit{void-in-cloud}}
\begin{document}

\title{The importance of void environment in cosmological statistics:}
\subtitle{A comparison across different void definitions}

%\subtitle{Revisiting void environment on the new VFs comparison era.}
%\title{Void Environment comparison Project: }
% \titlerunning{Galaxy Bias Profile of Cosmic Voids}
%\subtitle{A package for cosmic voids identification and analysis}

%%%%%%%%%%%%%%%%%%%%%%%%%%%%%%%%%%%%%%%%
% Please do not include ORCIDs next to author names.
% Only ORCIDs authenticated by individual authors in EDP Sciences editorial system will be taken into account.
% ORCIDs included here will be removed.
%%%%%%%%%%%%%%%%%%%%%%%%%%%%%%%%%%%%%%%%

   \author{Jorge F. Bustillos$^{1,2,5}$\thanks{E-mail:federicobustillos@mi.unc.edu.ar},
           Carlos M. Correa$^{3}$,
           Dante J. Paz $^{1,2}$,
           Andr\'es N. Ruiz$^{1,2}$,
           Alvaro R. Schachner$^{1,5}$,
           Sebastián R. Gualpa$^{1}$,
           Soumadeep Maiti$^{3}$,
           Juan B. Cabral$^{4,5}$ }

   \authorrunning{Jorge F. Bustillos et al.}
   \institute{
              Instituto de Astronomía Teórica y Experimental, CONICET-UNC, Laprida 854, X5000BGR C\'ordoba, Argentina. \and
              Observatorio Astron\'omico de C\'ordoba, Universidad Nacional de C\'ordoba, Laprida 854, X5000BGR C\'ordoba, Argentina. \and
              Max-Planck-Institut f\"ur Extraterrestrische Physik, Postfach 1312, Giessenbachstr, D-85741 Garching, Germany \and
              Gerencia De Vinculaci\'on Tecnol\'ogica, Comisi\'on Nacional de Actividades Espaciales (CONAE), Falda del Ca\~nete, C\'ordoba, Argentina.\and
              FAMAF, Universidad Nacional de C\'ordoba, Av. Medina Allende s/n , Ciudad Universitaria, X5000HUA Córdoba, Argentina
              }

\date{\today}%Received September 30, 20XX}

% \abstract{}{}{}{}{}
% 5 {} token are mandatory

\abstract
{The \viv{} and \vic{} dichotomy governs cosmic void evolution, yet existing
environmental classification schemes are calibrated to specific void-finding
algorithms and cannot be applied across catalogues built on different detection
principles.}
{We introduce \denv{}, a continuous parameter that characterises the evolutionary
state of each void by evaluating its integrated density contrast profile at a
physically motivated characteristic scale --- the scale at which the void
population spans the broadest diversity of evolutionary states, identified by
maximising the Shannon entropy of the catalogue-wide distribution. By
construction, \denv{} is agnostic to the void-finder's boundary and size
definitions, making it applicable to any void catalogue. We use it to test
whether evolutionary signatures are universal across void finders, and present \texttt{Void Finder Toolkit}, a public software package providing a unified pipeline for search, post process and analysis for several
widely used void-finding algorithms and their resulting catalogues.}
{We apply five void finders to real- and redshift-space galaxy catalogues
extracted from the \minerva{} $N$-body simulations. For each void, \denv{} is
computed from its integrated density profile. We obtain stacked profiles of integrated density contrast,
radial velocity, and redshift-space quadrupole moment under both conventional
size-based and \denv{}-based stacking, together with biparametric abundance maps
and the Void Environment Function (VEF) --- a new statistic characterising the
distribution of evolutionary states in a catalogue.}
{The entropy-based characteristic scale is stable across all five finders.
Environment-based stacking reveals overcompensation signatures in the most
evolved \vic{} objects with amplitudes substantially higher than those recovered
by conventional size-based stacking, alongside a smooth and continuous transition
between evolutionary states across all catalogues. Biparametric abundance maps
demonstrate that void size alone does not determine evolutionary state. The Void Environment Functions peak at mildly negative
\denv{} across all finders, indicating that the majority of voids populate the
expanding \viv{} regime.}
{The convergence of \denv{}-stacked profiles across all void finders establishes
void environment as a universal property of the cosmic web, independent of the
detection algorithm. Discrepancies under size-based stacking reflect differences
in the radius conventions adopted by each finder, not differences in void
physics. The density-threshold radius and \denv{} together constitute a compact
and physically complete biparametric description of a cosmic void: knowledge of
the void's size defined by a common density criterion and its evolutionary state
captured by \denv{} alone suffices to anticipate the morphology of the stacked
density profile, the amplitude and sign of the radial velocity field, and the
shape of the redshift-space quadrupole, independently of the void-finding
algorithm employed. The entropy-based framework and \vftk{} infrastructure
provide a physically motivated and reproducible foundation for precision
cosmological analyses with voids.}


\maketitle
\nolinenumbers % arXiv: desactiva números de línea activados por linenoaa en \maketitle

%%%%%%%%%%%%%%%%%%%%%%%%%%%%%%%%%%%%%%%%%%%%%%%%%%%%%%%%%%%%%%
% MAIN BODY

%%%%%%%%%%%%%%%%%%%%%%%%%%%%%%%%%%%%%%%%%%%%%%%%%%%%%%%%%%%%%%%%%%%%%%%%%%%%%%%%%%%%%%%%%%%%%%%%%%%%%%%%%%%%%%%%%%%%%%%%%%%%
%%%%%%%%%%%%%%%%%%%%%%%%%%%%%%%%%%%%%%%%%%%%%%%%%%%%%%%%%%%%%%%%%%%%%%%%%%%%%%%%%%%%%%%%%%%%%%%%%%%%%%%%%%%%%%%%%%%%%%%%%%%%

\section{Introduction}
\label{sec:introduction}

Cosmic voids represent the largest structures in the Universe, defined as
contiguous underdense regions in the large-scale matter distribution whose mean
matter density is less than 20\% of the cosmic mean \citep{pan2012cosmic}. These large scale structures, which occupy approximately 60--80\% of the total
volume of the cosmos, are bounded by the dense filaments, walls, and nodes of
the cosmic web, forming the complementary low-density phase of the large-scale
structure \citep{van2011cosmic}.

The identification of voids in galaxy surveys or simulations relies on
Void Finder (VF) algorithms that transform discrete tracer distributions into
catalogues of underdense regions. These algorithms differ fundamentally in their
density estimation, void-boundary definition, and post-processing, leading to
catalogues that can vary markedly in number, size, shape, and even the existence
of individual voids \citep{colberg2008aspen}. Early comparison projects, such as
the Aspen--Amsterdam Void Finder Comparison Project \citep{colberg2008aspen},
first revealed that different finders applied to the same dataset yield
non-interchangeable void populations. Subsequent benchmarks, including the SHED
comparison \citep{cautun_santiago-harvard-edinburgh-durham_2018,
paillas_santiago-harvard-edinburgh-durham_2019} and recent multi-catalogue
studies \citep{veyrat_comparison_2023,radinovic_alcockpaczynski_2024, Alfaro2026}, have
reinforced that algorithmic systematics can mimic or obscure the physical signal that
voids are meant to probe. Robust void science should employ at least two
independent VFs, making systematic cross-validation a central requirement when
computing void properties.

The concept of the cosmic environment of a void was first formalised by
\citet{sheth_hierarchy_2004} through the excursion-set formalism, which introduces
a two-barrier problem to explain the dual evolutionary paths of voids. In this
framework, voids can exist in two distinct states: the \viv{} mode, representing
underdense regions that continue to expand, and the \vic{} mode, describing voids
that are collapsing and will eventually vanish. This bimodality was later revisited
in \citet{ceccarelli_clues_2013} for spherical integrated-density
constrained voids, and by \citet{nadathur2017tracing} for watershed voids.
In the case of the former, they classified voids by means of their integrated density
contrast profile and found that smaller voids (S-type) typically correspond to
the \vic{} regime, while larger voids (R-type) are associated with the expanding
\viv{} regime; meanwhile for the latter, a $\lambda_v$ parameter accounted for a stage 
of an evolutionary mode of a particular void.
It has been shown that such distinction in modes has impact on
other statistical void properties such as the velocity profiles and void-tracer
cross-correlation function
\citep{paz_clues_2013,ruiz_clues_2015,lambas_sparkling_2016,
ceccarelli_sparkling_2016,lares2017voids, hamaus2014universal}.

Despite other analyses showing a similar trend \citep{hamaus2014universal}, it
is not clear whether this evolutionary nature of voids can be captured from other
available void catalogues. If this evolutionary trend is a genuine physical
property, it should be a recoverable feature across fundamentally different
void-finding algorithms. This leaves open the fundamental question of whether the
void environment exists as a property that can be accessed independently of the
detection method.

To address this gap, we introduce a new continuous parameter, \denv{}, that
quantifies the evolutionary environment of each void from its integrated density
profile alone, requiring knowledge of only the void centre. 
We further present the \texttt{Void Finder Toolkit} (hereafter \vftk{}), a public software package that manages the complete
void-finding pipeline for several widely used algorithms through a common
interface, enabling systematic, reproducible comparisons across multiple void
definitions. Using this framework, we test whether the environmental signature of
voids is universal or depends on the specific void definition.

The paper is structured as follows: \cref{sec:background} reviews the
theoretical foundations of void environment, surveys void-finding algorithms, and
identifies the challenges that motivate a unified framework.
 \cref  {sec:an_entropy-based_framework_for_void_environment_characterisation}
introduces the entropy-based classification scheme, defines \denv{}, and describes
the two stacking strategies employed throughout this work.
 \cref  {sec:data_and_software} describes the \minerva{} simulation suite,
the \vftk{} software, the five void catalogues produced for this study, and the
construction of the \zobovdelta{} catalogue, which is a catalogue derived from \zobov{} that satisfies integrated density constrains. \cref  {sec:results} presents
the systematic comparison of void statistics, including size and environment
functions, biparametric abundance maps, and stacked profiles of integrated
density, radial velocity, and quadrupole moment. \cref  {sec:discussion}
discusses the implications of these results. Finally,
 \cref  {sec:conclusions} summarises our main findings and their implications
for future void-based cosmological analyses.

%%%%%%%%%%%%%%%%%%%%%%%%%%%%%%%%%%%%%%%%%%%%%%%%%%%%%%%%%%%%%%%%%%%%%%%%%%%%%%%%%%%%%%%%%%%%%%%%%%%%%%%%%%%%%%%%%%%%%%%%%%%%
%%%%%%%%%%%%%%%%%%%%%%%%%%%%%%%%%%%%%%%%%%%%%%%%%%%%%%%%%%%%%%%%%%%%%%%%%%%%%%%%%%%%%%%%%%%%%%%%%%%%%%%%%%%%%%%%%%%%%%%%%%%%

\section{Void evolution, void finders, and the limits of current approaches}
\label{sec:background}

%%%%%%%%%%%%%%%%%%%%%%%%%%%%%%%%%%%%%%%%%%%%%%%%%%%%%%%%%%%%%%%%%%%%%%%%%%%%%%%%%%%%%%%%%%%%%%%%%%%%%%%%%%%%%%%%%%%%%%%%%%%%

This section reviews the theoretical and observational foundations that motivate
our analysis. We first describe the excursion-set framework for void evolution
and the observable signatures it predicts in void density and velocity profiles.
We then survey the landscape of void-finding algorithms, highlighting the
diversity of approaches and their defining assumptions. Finally, we identify the
specific challenges that arise when comparing void statistics across catalogues,
which set the stage for the unified framework introduced in
 \cref  {sec:an_entropy-based_framework_for_void_environment_characterisation}.

%%%%%%%%%%%%%%%%%%%%%%%%%%%%%%%%%%%%%%%%%%%%%%%%%%%%%%%%%%%%%%%%%%%%%%%%%%%%%%%%%%%%%%%%%%%%%%%%%%%%%%%%%%%%%%%%%%%%%%%%%%%%

\subsection{Fundamental void physics and evolutionary modes}
\label{subsec:fundamental_void_physics_and_evolutionary_modes}

The theoretical framework for void evolution was established by
\citet{sheth_hierarchy_2004} through the excursion-set formalism, which maps the
abundance of voids as a function of size onto a two-barrier first-crossing
problem. Two critical density thresholds govern the outcome: the
shell-crossing barrier $\Delta_v$, which marks the dynamical maturity of a
newly formed void, and the collapse barrier $\Delta_c$, corresponding to the
threshold for spherical collapse \citep{peebles1980large}. Both thresholds are
defined in terms of the integrated density contrast,
\begin{equation}
\Delta(r) = \frac{3}{r^{3}} \int_{0}^{r} \delta(r')\, r'^{2}\, \mathrm{d}r',
\end{equation}
where $\delta(r) = \rho(r)/\overline{\rho} - 1$ is the local density contrast,
$\rho(r)$ is the matter density enclosed within radius $r$, and
$\overline{\rho}$ is the mean density of the Universe. $\Delta(r)$ measures the
mean density contrast within a sphere of radius $r$ and is the quantity
directly relevant for the spherical evolution model. For an Einstein--de Sitter
universe, the linear threshold values are $\Delta_v = -2.81$ for
shell-crossing and $\Delta_c = 1.686$ for complete collapse \citep{sheth_hierarchy_2004}.

The competition between these two barriers gives rise to two distinct
evolutionary channels. In the \viv{} mode, an underdense region embedded within
a larger-scale underdensity expands freely and hierarchically merges with
neighbouring voids. In the \vic{} mode, small voids embedded in regions that
subsequently collapse are compressed and eventually erased. A single-barrier
model that accounts only for shell-crossing predicts an unphysical overabundance
of arbitrarily small voids; introducing $\Delta_c$ suppresses this excess by
removing \vic{} objects from the count, thereby imposing a physical small-scale
cut-off on the void size function (VSF).

Throughout this work we follow the terminology of \citet{hamaus2014universal}
and adopt the terms \emph{overcompensation} and \emph{undercompensation} to
describe, respectively, the case where the integrated density profile $\Delta(r)$
attains positive values ($\Delta > 0$) and the case where it remains negative
throughout. The term \emph{compensation wall} (equivalently, \emph{overdense
ridge}) is reserved for the positive peak in the differential density profile
$\delta(r)$, which is a distinct quantity: even when $\Delta(r)$ does not cross
zero, $\delta(r)$ can display a positive ridge, since the latter is a local
property of the density field whereas the former is its volume-weighted integral.

The two evolutionary modes leave characteristic, complementary imprints on the
integrated density and radial velocity profiles of voids \citep{ceccarelli_clues_2013, paz_clues_2013, hamaus2014universal, nadathur2017tracing}, which were first
systematically exploited observationally by \citet{ceccarelli_clues_2013}. Using
a spherical, integrated-density-constrained void finder applied to the Sloan
Digital Sky Survey (SDSS), they examined the stacked integrated density profiles
in the radial range $[2, 3]\,R_{\rm V}$, where $R_{\rm V}$ is the void radius.
This range was chosen because it contains the overdense wall characteristic of
\vic{} voids while exhibiting a clear contrast with the monotonically rising
profiles of \viv{} voids. Each void was assigned the maximum value of its
integrated density profile within this range, $\Delta_{\rm max}$, with
$-1 \leq \Delta_{\rm max}$. Voids with $\Delta_{\rm max} > 0$ were labelled
S-type and associated with the \vic{} mode; those with $\Delta_{\rm max} \leq 0$
were labelled R-type and associated with the \viv{} mode.

The two populations differ markedly in their statistical profiles
\citep{ceccarelli_clues_2013, paz_clues_2013, ruiz_clues_2015,
lambas_sparkling_2016, lares2017voids}. R-type voids show integrated density
profiles that approach the mean density of the Universe asymptotically from
below, never crossing $\Delta = 0$; their radial velocity profiles are
everywhere outflowing and decrease monotonically toward zero at large distances.
S-type voids, by contrast, develop a pronounced overcompensation: the integrated
density rises above the cosmic mean, reaches a maximum, and then returns toward
zero from positive values. Correspondingly, their radial velocity profiles
exhibit a sign change — the outflowing velocity decreases, passes through zero,
and reaches negative values indicative of coherent infall into the surrounding
overdense shell. These kinematic differences also propagate into the redshift-space
anisotropies, generating elongated or contracted correlation isocontours, and therefore  distinct quadrupole and hexadecapole signatures for the two
populations \citep{paz_clues_2013, hamaus2017multipole, correa2019non}.

A complementary approach was developed by \citet{nadathur2017tracing} for a particular watershed void finder (see \textit{Topological and tessellation (watershed) methods} in \cref{sec:appendix_algorithms}). They defined a continuous environmental
parameter
\begin{equation}
\lambda_v = \bar{\delta}_v \, R_{\rm V}^{1.2},
\end{equation}
where $\bar{\delta}_v$ is the mean density contrast of all tracers enclosed
within the void, and $R_{\rm V}$ is the void effective radius. Voids are
classified as \viv{} when $\lambda_v < 0$ and \vic{} when $\lambda_v > 0$, but
the parameter also enables a continuous stacking analysis. When void samples of
similar $\lambda_v$ are combined into stacked density profiles, a clear
evolutionary spectrum emerges: samples with the most positive $\lambda_v$ values
exhibit pronounced overcompensation, with the integrated density rising well
above the cosmic mean before returning asymptotically toward it; as $\lambda_v$
decreases toward negative values, this ridge diminishes progressively until
it disappears entirely, replaced by profiles that approach the mean from below.
This continuous variation demonstrates that the evolutionary information is
encoded in the density profiles as a spectrum, not merely as a binary state.

A further antecedent was provided by \citet{schuster2023voids}, who define
a continuous classification parameter directly from the density profile.
For each void they evaluate the mean tracer density contrast integrated over
the full void volume,
\begin{equation}
    \Delta_t = \hat{n}_{\rm avg} - 1,
\end{equation}
where $\hat{n}_{\rm avg}$ is the mean number density of tracers enclosed
within the void boundary in units of the cosmic mean.  Positive values
($\Delta_t > 0$) identify overcompensated \vic{} objects, while negative
values ($\Delta_t < 0$) correspond to undercompensated \viv{} voids.
By stacking voids grouped by $\Delta_t$ rather than by size,
\citet{schuster2023voids} recover a clear evolutionary spectrum in the
stacked density and velocity profiles, confirming that a continuous
density-based parameter carries discriminating power beyond conventional
size-based stacking.

All three approaches, however, are specific to particular void-finding
algorithms.
The R/S classification relies on the range $[2, 3]\,R_{\rm V}$, which is
calibrated to the radius definition of the spherical integrated-density finder
of \citet{ceccarelli_clues_2013}; applying the same fixed range to catalogues
with different size definitions would misplace the classification window relative
to the physical location of the density wall. The $\lambda_v$ parameter poses a
different limitation: because it involves the mean density of all tracers
enclosed within the void volume, it can attain positive values only for the implemented void finder
and similar watershed finders that by construction include overdense wall
material within the void boundary. Density-threshold finders (see \textit{Geometrical and integrated-density-threshold methods} in \cref{sec:appendix_algorithms}), which restrict the void interior to regions with
$\Delta \leq -0.8$, will by definition have $\bar{\delta}_v < 0$ for all voids,
making positive $\lambda_v$ physically inaccessible.  The $\Delta_t$ parameter
of \citet{schuster2023voids} shares this same void-specific limitation: being
defined as the mean density contrast integrated over the full void volume, its
sign depends on whether the finder's boundary encloses overdense wall material
or not.  Density-threshold finders, for which the void interior is by
construction restricted to underdense regions, will always yield $\Delta_t < 0$,
making the \vic{} identification via $\Delta_t > 0$ inaccessible for those
catalogues.  A classification scheme that is agnostic to the finder's boundary
definition is therefore needed to recover the evolutionary information across
heterogeneous void catalogues.

%%%%%%%%%%%%%%%%%%%%%%%%%%%%%%%%%%%%%%%%%%%%%%%%%%%%%%%%%%%%%%%%%%%%%%%%%%%%%%%%%%%%%%%%%%%%%%%%%%%%%%%%%%%%%%%%%%%%%%%%%%%%

\subsection{Void-finding algorithms}
\label{subsec:void-finding_algorithms}

Void finders can be grouped into four broad families
\citep{contarini2026era, lavaux_precision_2010, paz2023guess}:
(i)~\textit{topological and tessellation (watershed) methods}, which define
voids as basins around local density minima (e.g.\ \zobov{},
\revolvervoxelvoxel{}); (ii)~\textit{geometrical and integrated-density-threshold
methods}, which grow void regions until a fixed integrated-density contrast
threshold is reached (e.g.\ \sparkling{}, \popcorn{}, \pylians{});
(iii)~\textit{dynamical void finders}, which use velocity or
displacement-field divergence to define void boundaries; and
(iv)~\textit{heuristic, evolutionary, and machine-learning finders}, which
frame void detection as an optimisation or classification problem. The five
void finders used in this work --- \zobov{}, \revolvervoxelvoxel{},
\sparkling{}, \popcorn{}, and \pylians{} --- span families (i) and (ii);
their detailed descriptions and parameters are provided in
\cref{sec:appendix_algorithms}.

\subsection{Challenges in void statistics}
\label{subsec:challenges_in_void_statistics}

Void catalogues produced by different algorithms are not interchangeable,
because the two most fundamental void properties — centre location and spatial
extent — are defined differently by each family of finders. For the location,
density-constrained finders such as \sparkling{}, \popcorn{}, and \pylians{}
typically place the centre at the deepest local density minimum within the
growing sphere, whereas \zobov{} and similar watershed finders place it at the
most underdense Voronoi cell; \vide{} and \revolvervoxelvoxel{} further displace the
centre to the volume-weighted barycentre \citep{sutter2015vide,
2019ascl.soft07023N}, and \texttt{BitVF} locates it at the cell of minimum
divergence. For the size, density-constrained finders assign $R_{\rm V}$ from
the integrated-density threshold, yielding compact, well-defined boundaries,
while watershed finders propagate the region outward until a linking density is
reached, typically producing larger structures that encompass overdense wall
material. These fundamental differences mean that two void catalogues drawn from
the same simulation can disagree substantially on the number, size, spatial distribution and even the
existence of individual objects.

Such discrepancies have been documented across a series of comparison projects.
\citet{colberg2008aspen} applied thirteen distinct VFs to the same
Millennium Simulation volume and found that while all methods broadly agreed on
the location of the largest void, they differed substantially in the number,
internal substructure, and very existence of smaller voids. The
Santiago–Harvard–Edinburgh–Durham (SHED) comparison
\citep{cautun_santiago-harvard-edinburgh-durham_2018,
paillas_santiago-harvard-edinburgh-durham_2019} demonstrated that the
sensitivity of void catalogues to modified gravity depends on the algorithm
used, with different finders recovering different signatures of chameleon $f(R)$
and Vainshtein-screened models. \citet{davies2021optimal} showed that the
choice of void finder significantly affects the lensing signal and inferred
cosmological constraints from weak-lensing convergence maps. Recent comparisons
also reveal discrepancies between \zobov{} and density-constrained finders in
the VSF, radial velocity profiles, velocity dispersion, and correlation function
\citep{radinovic_alcockpaczynski_2024, contarini2026era}.

A further systematic bias arises in void stacking. The standard procedure aligns
void centres and combines surrounding tracers to construct a single spherically
symmetric stack, then divides samples by void size before stacking, since voids
of different radii are expected to have different dynamical properties. Many
analyses also rescale distances by $R_{\rm V}$ to align features, placing, for
example, the density wall at $r = R_{\rm V}$ for density-constrained finders.
Both steps introduce a dependence on the void size as defined by the specific
algorithm: the rescaling anchors the stack to the finder's particular radius
definition, and the size-based binning partitions the sample according to that
same definition. As a result, any stacked statistic — the density profile, the
velocity profile, or the redshift-space multipoles — is tied to the particular
finder's size convention, making direct comparison across catalogues ambiguous.

Void catalogues are therefore not interchangeable, yet they retain some
similarity in their statistical outputs. This suggests that different algorithms
do recover genuine physical information about underdense regions, but that this
information is partly obscured by algorithm-specific conventions. The challenge
is to disentangle the physical content — in particular the evolutionary
information encoded in the void environment — from the algorithmic systematics.
We address this challenge in
 \cref  {sec:an_entropy-based_framework_for_void_environment_characterisation}.

\section{An entropy-based framework for void environment characterisation}
\label{sec:an_entropy-based_framework_for_void_environment_characterisation}

Having established in \cref{sec:background} that existing environmental
parameters are calibrated to specific void finders and cannot be applied across
heterogeneous catalogues, this section introduces a unified framework that
addresses this limitation.  We develop a physically motivated description of the
void environment that relies solely on the integrated density contrast profile ---
a quantity accessible from any catalogue given only the void centre --- and use it
to define a characteristic scale through Shannon entropy maximisation.  Evaluating
the profile at that scale yields \denv{}, a continuous evolutionary parameter
that is agnostic to the finder's boundary and size definitions.
\cref{subsec:the_void_as_a_collection_of_environments} establishes the physical
basis of the framework; \cref{subsec:the_entropy_criterion_and_delta_env}
presents the entropy criterion, defines \denv{}, and introduces the Void
Environment Function.

%%%%%%%%%%%%%%%%%%%%%%%%%%%%%%%%%%%%%%%%%%%%%%%%%%%%%%%%%%%%%%%%%%%%%%%%%%%%

\subsection{The void as a collection of environments}
\label{subsec:the_void_as_a_collection_of_environments}

A cosmic void is not simply any underdense region in the large-scale structure.
It is a dynamically active object whose surrounding density and velocity fields
carry information about its evolutionary history, as described in
 \cref  {sec:background}.  The goal of this section is to translate this
physical picture into a self-consistent framework that can be applied to any
void catalogue, regardless of the finder employed. Expressing each finder's output in
terms of these environments makes the comparison physically transparent and
finder-independent. The framework also provides a validation criterion: an
object that does not exhibit the characteristic succession of \textit{core}, \textit{dynamical zone of influence}, and \textit{outskirts} (Defined in this section) in its $\Delta(r)$ profile is not a genuine cosmic void,
but an arbitrary underdense patch.

The key observable we adopt is the integrated density contrast profile
$\Delta(r)$, introduced in
 \cref  {subsec:fundamental_void_physics_and_evolutionary_modes}.  This
statistic has a direct physical connection to the mean radial peculiar velocity
of tracers through the continuity equation.  In the linear regime, the mean
radial outflow velocity at radius $r$ from a void centre satisfies \citep{peebles1980large}
\begin{equation}
    v_r(r) = -\frac{f\,H(z)}{b\,(1+z)}\,\frac{r}{3}\,\Delta(r),
    \label{eq:velocity_delta}
\end{equation}
where $f \equiv d\ln D/d\ln a$ is the linear growth rate, $b$ is the linear
galaxy bias, and $H(z)$ is the Hubble parameter at redshift $z$.  This
proportionality means that the shape of $\Delta(r)$ encodes the kinematic state
of the void at every radius: the sign reversal in $v_r$ that characterises
\vic{} evolutionary mode---with infall towards the surrounding overdense
wall---corresponds directly to the change of sign of $\Delta(r)$ at the wall
location (\cref  {subsec:fundamental_void_physics_and_evolutionary_modes}).

A practical advantage of $\Delta(r)$ over other diagnostics is that computing it
requires knowledge of only the void centre, with no dependence on the void
boundary, the void size, or any other finder-specific quantity.  As a result,
the only algorithmic bias carried into the profile calculation is the centre
position; the profile itself is universally accessible to any void catalogue.
This contrasts with statistics such as the void size function, which requires a
well-defined void radius, which is a parameter entirely dependent on the void
finding method.

Individual void profiles are not arbitrary: their morphology is governed by the
evolutionary mode of the void.  Void-in-cloud objects display a steeply rising $\Delta(r)$ that crosses
zero and reaches positive values --- a signature of overcompensation ---
producing the infall velocity signal identified by
\citet{ceccarelli_clues_2013}, who classified these as S-type voids
on the basis of $\Delta(r_{\rm max}) > 0$. Void-in-void objects, by contrast, remain undercompensated throughout:
$\Delta(r)$ rises slowly from the central minimum and approaches the
mean density monotonically, never crossing zero, consistent with a
configuration in which the surrounding walls have been progressively
dispersed through successive void mergers \citep{sheth_hierarchy_2004}.
These systematic differences in profile morphology --- overcompensation
versus undercompensation --- motivate a classification of the void
environment based on $\Delta(r)$.

The behavior described above leads to the following three-part description of
the void environment, applicable to any void definition:

\begin{itemize}

    \item \textbf{Void Core}: An underdense region at the centre of the void,
    characterised by a fixed value of integrated density $\Delta_{\rm thr}$, at which shell crossing is reached. By fixing this barrier, underdense regions can be properly classified as voids or not. In an Einstein--de~Sitter universe, for example, the value of this non-linear barrier is $-0.8$
    \citep{sheth_hierarchy_2004}. Objects denser than this threshold might be
    voids under formation, and not properly labelled as voids. Some
    finders---notably \zobov{}---produce objects whose integrated density
    profiles do not reach this depth; these cases are addressed in
 \cref  {subsec:zobov-delta_catalogue} and in \cref{sec:appendix_zobov}.
    Fixing this threshold also defines a universal void radius $R_\Delta$ as the
    distance at which the integrated density profile first attains
    $\Delta_{\rm thr}$; this is the physically motivated size coordinate whose
    abundance is predicted by the excursion-set void size function
    \citep{jennings2013abundance}, making $R_\Delta$ the natural,
    finder-independent basis for void size statistics.

    \item \textbf{Void Dynamical Zone of Influence}: The region surrounding the
    core in which dynamical effects remain significant.  The integrated density
    rises from the core minimum towards the mean density ($\Delta = 0$), and the
    radial velocity of tracers remains positive (outflowing) while $\Delta < 0$.
    For \vic{} modes this rise is steep, crossing into overcompensation
    ($\Delta > 0$); for \viv{} modes it is gradual and monotonic, remaining
    undercompensated ($\Delta < 0$) throughout.  For \vic{} objects, the outer
    boundary of this zone is marked by the overcompensated wall ($\Delta > 0$),
    where the radial velocity changes sign from outflow to infall owing to
    gravitational attraction toward the overdense shell; this is precisely the
    region probed by the shell criterion of \citet{ceccarelli_clues_2013}, who
    identified S-type voids on the basis of $\Delta > 0$ in the range
    $[2,3]\,R_{\rm V}$.  For \viv{} modes the outer boundary is diffuse, with
    no velocity sign change.

    \item \textbf{Void Outskirts}: Beyond the dynamical zone of influence, void
    effects cease and the density field approaches the universal mean
    ($\Delta \to 0$) asymptotically.  For \vic{} objects this region corresponds
    to the decay of the overcompensation peak back toward the mean density once
    the wall has been fully traversed; for \viv{} objects it is the smooth
    continuation of the monotonic rise toward $\Delta = 0$.

\end{itemize}

This three-part description provides a universal basis for comparing void
catalogues from different finders.  Different algorithms implicitly delimit
different subsets of these environments: density-constrained finders typically
capture only the void core, whereas watershed or dynamical finders extend their
definition beyond the zone of influence.

%%%%%%%%%%%%%%%%%%%%%%%%%%%%%%%%%%%%%%%%%%%%%%%%%%%%%%%%%%%%%%%%%%%%%%%%%%%%

\subsection{The entropy criterion}
\label{subsec:the_entropy_criterion_and_delta_env}

The evolutionary modes of cosmic voids
leave characteristic imprints on their integrated density profiles: \vic{}
objects develop overcompensation, with $\Delta(r)$ crossing zero and reaching
positive values, while \viv{} objects remain undercompensated, with profiles
that approach the mean density monotonically from below, never crossing
$\Delta = 0$. Building on the framework introduced in
\cref{subsec:the_void_as_a_collection_of_environments}, we now present a
method to extract these evolutionary signatures from any void catalogue,
regardless of the finder employed.

Each void can be regarded as occupying a particular
evolutionary state, encoded in its surrounding density field.  Rather than
assigning discrete labels to these states---as in the binary S-type/R-type
classification of \citet{ceccarelli_clues_2013}---we seek a continuous variable
that captures the full spectrum of evolutionary conditions, much like the
$\lambda_v$ in \cite{nadathur2017tracing} captures different evolutionary
behaviour for different values of the variable.  Such a variable would naturally
allow a subsequent binarisation consistent with existing approaches, while
retaining the richer information of a continuous description.

The classification of each void at a given $k$ consists in evaluating its
normalised integrated density contrast:
\begin{equation}
    \Delta_k \equiv \Delta(k\,R_\Delta).
\end{equation}
where $R_{\Delta}$ is a normalization scale for the profiles. At this
normalization scale all the void profiles attain $\Delta_{\rm thr}$. 

\begin{equation}
    \Delta_{\rm thr} \equiv \Delta_1  \equiv \Delta(1 \times R_\Delta).
\end{equation}

For voids
identified in the matter density field, $\Delta_{\rm thr}$ has a physical
interpretation as the non-linear shell-crossing barrier of the excursion-set
framework \citep{sheth_hierarchy_2004}; for voids identified through biased
tracers such as galaxies or haloes, the value of $\Delta_{\rm thr}$ is instead
a convention, since the tracer density contrast does not coincide with the
underlying matter density contrast.

For the entire void catalogue, and a particular $k$ election, we get an
empirical distribution of values $\{\Delta_{k}\}_{i=1}^{N_{\rm voids}}$,
representing the distribution of evolutionary states at scale $k$. To quantify
the diversity of these states, a natural theoretical quantity is the
differential entropy of the underlying probability density $f(\Delta_k)$:

\begin{equation}
    h(k) = -\int f(\Delta_k)\,\log f(\Delta_k)\,\mathrm{d}\Delta_k,
\end{equation}
which measures the spread of evolutionary states at scale $k$. Since we work
with empirical samples rather than an analytical distribution, $f(\Delta_k)$ is
not available in closed form; we therefore estimate $h(k)$ via the Shannon
entropy \citep{shannon1948mathematical} of a histogram approximation:
\begin{equation}
    H(k) = -\sum_{i=1}^{N_{\rm bins}} p_i(k)\,\log\,p_i(k),
    \label{eq:entropy}
\end{equation}
where $p_i(k) = n_i(k)/N_{\rm voids}$ is the fraction of voids whose
$\Delta_{\rm k}$ falls within the $i$-th bin of a uniform partition of the
$\Delta$ axis, with $n_i(k)$ the corresponding count, and $\sum_i p_i = 1$ by
construction.  Low entropy indicates that most voids occupy similar evolutionary
states at scale $k$; high entropy indicates that voids are distributed broadly
over many distinct states.

Normalising each void profile to its own $R_\Delta$ ensures that at the
dimensionless scale $k = 1$ every void in the sample has, by construction, the
same integrated density value \dthr{}, so that the entropy of the population at
that scale is exactly zero. The choice of \dthr{} is treated as a free
parameter; its influence on the results is assessed in \cref{sec:results}.

It is worth noting that the requirement of reaching \dthr{} imposes a selection
on the void sample.  Some void finders, notably \zobov{}, may produce objects
whose integrated density profiles do not attain deep threshold values (e.g.\
objects with minimum $\Delta$ above $-0.6$), which lie outside the core region
as defined in \cref{subsec:the_void_as_a_collection_of_environments}.  We
relax the strict core requirement in order to include such objects in the
analysis in principle, while acknowledging that for a given choice of \dthr{},
voids whose profiles do not reach that value will be excluded from the entropy
calculation. This also motivates a re-definition of \zobov{}: \zobovdelta{} which is a derived catalogue where the core requirement is enforced (See \cref{sec:appendix_zobov}).

The discretisation of $H(k)$ requires choosing a bin width $b_w$; the
robustness of $k_{\rm char}$ with respect to $b_w$ and sample size is
demonstrated in \cref{sec:appendix_profiles}.

\subsection{Expected behaviour of $H(k)$}
\label{subsec:expected_behaviour_H}

The entropy curve has a well-defined structure that follows directly from the
physics of void profiles.  At $k = 1$, every normalised profile attains the
value \dthr{} by construction, so all voids occupy the same state and
$H(1) = 0$ exactly.  At large $k$, all profiles converge asymptotically towards
the mean density of the Universe ($\Delta \to 0$), concentrating the
distribution once again in a narrow range of states, so $H(k) \to 0$ as
$k \to \infty$. A graphical representation of this behaviour can be found in \cref{fig:entropy} in \cref{sec:appendix_profiles}.

At intermediate scales, the profiles diverge according to their evolutionary
histories. Void-in-cloud objects develop overcompensation, reaching positive
$\Delta$ values, ultimately reaching the mean density of the universe from
positive $\Delta$ values. Meanwhile, void-in-void objects remain at negative
$\Delta$ and approach the mean gradually from negative $\Delta$ values.  This
divergence populates a broad and diverse range of states, driving the entropy to
a maximum.  As the outermost scales are reached and all profiles converge
towards $\Delta = 0$, the state diversity diminishes and the entropy decays back
to zero.

We define the \emph{characteristic scale}
% [Responde al Comentario 5: se añaden paréntesis para notación funcional]
%
\begin{equation}
    k_{\rm char} = \arg\max_k\bigl(H(k)\bigr)
\end{equation}
as the value of $k$ at which the Shannon entropy is maximised.  This is the
scale at which the void population simultaneously spans the broadest
distribution of evolutionary states, and therefore the most informative
distance at which to perform the classification.  The corresponding physical
distance is
\begin{equation}
    d_{\rm char} = k_{\rm char}\,R_\Delta,
\end{equation}
and the evolutionary variable assigned to each void is
\begin{equation}
    \Delta_{\rm env} \equiv \Delta(d_{\rm char}).
    \label{eq:delta_env}
\end{equation}
%
% [Responde al Comentario 6: se expande la justificación de por qué d_char
%  cae en la zona de máxima información evolutiva]

By construction, $d_{\rm char}$ lies within the dynamical zone of influence
of the void, where the evolutionary information encoded in the density and
velocity profiles is most accessible. This follows directly from the behaviour
of the void population across the three characteristic regions:

\begin{itemize}
    \item At the void core ($k \lesssim 1$), all voids share a similar behaviour:
the interior is largely devoid of tracers, and the integrated density profile
remains nearly flat --- close to its minimum value --- across the sample. All
objects are effectively indistinguishable within this region, which therefore
carries no discriminating power.

\item At the void outskirts ($k \to \infty$), the situation is symmetric: all
profiles have already converged asymptotically towards the mean density of the
Universe ($\Delta \to 0$), and the velocity field likewise vanishes. The
dynamical influence of the void has been exhausted, and the remaining
profile-to-profile differences are negligibly small. Here too, the population
occupies a narrow range of states, and no evolutionary signature survives.

\item The intermediate dynamical zone, $k \gtrsim 1$, is where the most information
about evolutionary modes can be found. Here, void profiles show their maximum
variation as they depart from the mean density of the Universe, exhibiting the
distinctive features of the \vic{} and \viv{} modes as described in  \cref{subsec:the_void_as_a_collection_of_environments}. The void
population therefore spans the broadest possible range of states within this
region, driving the Shannon entropy to its maximum.
\end{itemize}

\subsection{The Void Environment Function}
\label{subsec:the_void_environment_function}

The distribution of \denv{} values across a void catalogue constitutes the
Void Environment Function (VEF), defined as the number density of voids per
unit \denv{} interval:
\begin{equation}
    \mathrm{VEF}(\Delta) \equiv \frac{1}{V}\frac{\mathrm{d}N}{\mathrm{d}\Delta_{\rm env}},
    \label{eq:vef}
\end{equation}
where $N$ is the number of voids and $V$ is the survey volume. The VEF is
defined as an empirical analogue of the VSF: it replaces the size axis with the
continuous evolutionary parameter \denv{}, following the same functional form
but without the theoretical grounding that the VSF possesses through the
excursion-set framework \citep{sheth_hierarchy_2004, jennings2013abundance}.
While the VSF quantifies the number density of voids per interval of void sizes,
the VEF characterises the number density of voids across the spectrum of
evolutionary states. The VEF as an observational quantity provides a direct
measure of the distribution of \viv{} and \vic{} objects in a given catalogue.

% %%%%%%%%%%%%%%%%%%%%%%%%%%%%%%%%%%%%%%%%%%%%%%%%%%%%%%%%%%%%%%%%%%%%%%%%%%%%%%%%%%%%%%%%%%%%%%%%%%%%%%%%%%%%%%%%%%%%%%%%%%%%
% %%%%%%%%%%%%%%%%%%%%%%%%%%%%%%%%%%%%%%%%%%%%%%%%%%%%%%%%%%%%%%%%%%%%%%%%%%%%%%%%%%%%%%%%%%%%%%%%%%%%%%%%%%%%%%%%%%%%%%%%%%%%

\section{Data and software}
\label{sec:data_and_software}

This section describes the numerical data and software tools employed in this work. \Cref{subsec:the_minerva_simulations} presents the \minerva{} $N$-body simulation suite, which provides the halo catalogues to which the void finders are applied. \Cref{subsec:the_void_finder_toolkit} describes \vftk{}, the unified software framework that manages the void-finding pipeline and enables the systematic cross-comparison carried out in this study.

%%%%%%%%%%%%%%%%%%%%%%%%%%%%%%%%%%%%%%%%%%%%%%%%%%%%%%%%%%%%%%%%%%%%%%%%%%%%

\subsection{The Minerva simulations}
\label{subsec:the_minerva_simulations}

We used the \minerva{} $N$-body simulation suite \citep{grieb_gaussian_2016}
as the primary dataset for this analysis.  The suite comprises 300 independent
realisations, each following the gravitational evolution of $1000^3$ dark matter
particles within a periodic cubic box of side length $1500\hmpc$, assuming a
flat $\Lambda$CDM cosmology with $\Omega_m = 0.285$, $\Omega_\Lambda = 0.715$,
$h = 0.695$, $n_s = 0.9632$, and $\sigma_8 = 0.828$.  The data employed in
this work are 300 HOD galaxy catalogues constructed by populating the dark
matter haloes identified in each \minerva{} realisation with galaxies following
a standard halo occupation distribution (HOD) model, at a snapshot redshift of
$z = 0.57$.

To study redshift-space distortions, we shifted each galaxy from real to
redshift space.  We adopted the distant-observer approximation and designated
the axis with subscript~3 as the line-of-sight (LOS) direction, so that $x_3$
gives the real-space LOS coordinate.  The redshift-space counterpart $s_3$ was
computed as:
\begin{equation}
    s_3 = x_3 + v_3 \frac{(1 + z)}{H(z)},
    \label{eq:rsd_shift}
\end{equation}
where $v_3$ is the LOS component of the peculiar velocity in real space and
$H(z)$ is the Hubble parameter at the snapshot redshift.  For the assumed flat
$\Lambda$CDM cosmology:
\begin{equation}
    H(z) = 100h\sqrt{\Omega_m(1+z)^3 + \Omega_\Lambda},
    \label{eq:hubble}
\end{equation}
with $H(z)$ in units of $\mathrm{km~s^{-1}~Mpc^{-1}}$.

For each of the 300 \minerva{} realisations, our toolkit processed two
distinct configurations:
\begin{itemize}

    \item \textbf{Real-space catalogue}: Built from the true comoving positions
    of the galaxies, free of kinematic distortions.

    \item \textbf{Redshift-space catalogue}: Built from positions shifted along
    the $x_3$-axis according to Eq.~\eqref{eq:rsd_shift}.

\end{itemize}

%%%%%%%%%%%%%%%%%%%%%%%%%%%%%%%%%%%%%%%%%%%%%%%%%%%%%%%%%%%%%%%%%%%%%%%%%%%%

\subsection[Void Finder Toolkit]{Void Finder Toolkit\footnote{\url{https://github.com/FeD7791/voidFinderProject.git}}}
\label{subsec:the_void_finder_toolkit}

To enable a systematic cross-comparison of void finders, we developed the
\texttt{Void Finder Toolkit} (\vftk{}), a Python-based toolkit designed to
manage the complete void-finding pipeline.  \vftk{} separates the
void-finding process into three main components: the \emph{input}, the
\emph{model}, and the \emph{output}.  The input component encapsulates the
information associated with the tracer simulation setup and provides routines
for statistical analysis, filtering, and visualisation.  The model component
provides wrappers for several widely used void-finding algorithms, referred
to as \emph{models}, and exposes them through a common interface; this allows
the user to specify the relevant input parameters without having to manage
finder-specific file handling or execution procedures.  The output component
casts the results of each finder into a common representation, providing a
unified interface for analysing and manipulating void catalogues.  This
includes routines for computing standard void statistics and profiles ---
such as the integrated density contrast, radial velocity and
velocity-dispersion profiles, the void--galaxy cross-correlation function and its multipoles,
and the void size function --- as well as utilities for catalogue filtering,
visualisation, and pipeline management.

This architecture facilitates the systematic comparison of void catalogues
produced by different algorithms while remaining independent of the specific
finders implemented.  Outputs from additional void finders can be
incorporated by casting their catalogues into the common output
representation, without requiring changes to the subsequent analysis
procedures.  A detailed technical description of \vftk{} is beyond the scope
of this work and will be presented separately.

In this work, we used \vftk{} to process the catalogues produced by its
implemented void-finder wrappers.  This provided a consistent framework for
applying the same analysis pipeline to catalogues generated by different
algorithms, allowing us to test both the robustness and universality of the
proposed environmental signature while simultaneously demonstrating the
capabilities of \vftk{} in a systematic multi-finder study.

%%%%%%%%%%%%%%%%%%%%%%%%%%%%%%%%%%%%%%%%%%%%%%%%%%%%%%%%%%%%%%%%%%%%%%%%%%%%

%\subsection{Implemented void finders}
%\label{subsec:implemented_void_finders}

For this study, the void finders implemented in \vftk{} were:
\zobov{}\footnote{\url{http://skysrv.pha.jhu.edu/~neyrinck/voboz/zobovhelp.html}},
\revolvervoxelvoxel{}\footnote{\url{https://github.com/seshnadathur/Revolver}},
\sparkling{}\footnote{\url{https://gitlab.com/andresruiz/Sparkling}},
\popcorn{}\footnote{\url{https://gitlab.com/dante.paz/popcorn\_void\_finder}},
and
\pylians{}\footnote{\url{https://github.com/franciscovillaescusa/Pylians}}.
The overall functioning of these algorithms is described in \cref{sec:appendix_algorithms}, and the adopted parameters are listed in \cref{tab:void_finders}.  All five finders have wrappers
implemented in \vftk{}.

%%%%%%%%%%%%%%%%%%%%%%%%%%%%%%%%%%%%%%%%%%%%%%%%%%%%%%%%%%%%%%%%%%%%%%%%%%%%

\subsection{\zobovdelta{} catalogue}
\label{subsec:zobov-delta_catalogue}

Watershed void finders do not impose a fixed density threshold, so
their native void boundaries may extend into overdense ridge material, making
raw \zobov{} catalogues incompatible with the density-threshold framework of
\cref{sec:an_entropy-based_framework_for_void_environment_characterisation}.
To incorporate \zobov{}-based centres into the cross-catalogue comparison, we
constructed the \zobovdelta{} catalogue by (i)~discarding coreless objects
whose integrated density profiles do not reach $\Delta_{\rm thr}$, and
(ii)~reassigning the radius of each surviving centre to $R_\Delta$ using a
nearest-neighbour density estimator. The full construction procedure and its
relation to prior approaches in the literature are detailed in
\cref{sec:appendix_zobov}.

\section{Results}
\label{sec:results}

We present the results in three parts. We first characterise the void catalogues
produced by each finder through their size and environment distributions. We then
examine profiles obtained through conventional size-based stacking. Finally, we
present profiles obtained through environment-based stacking, grouped by \denv{}.

\subsection{Void catalogues: size and environment distributions}
\label{subsec:size_and_environment_distributions}

\begin{figure}
    \centering
    \includegraphics[width=1.0\linewidth]{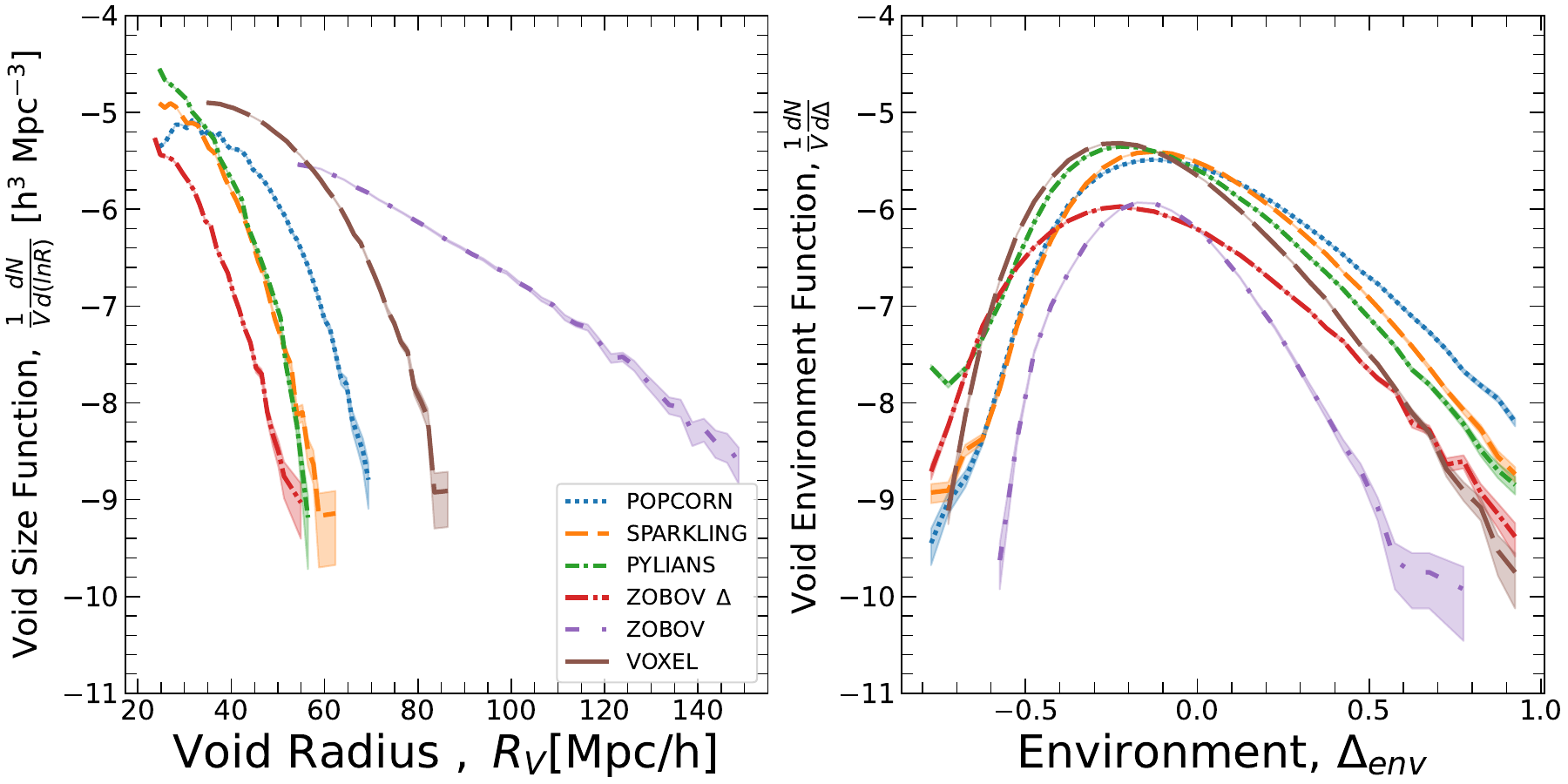}
    \caption{\textit{Left}: Void Size Function $\mathrm{d}N/\mathrm{d}R_{\rm V}$ ($\hmpc$) for each VF catalogue. \textit{Right}: Void Environment Function $\mathrm{d}N/\mathrm{d}\Delta_{\rm env}$, colour-coded identically.}
    \label{fig:vsf_vef}
\end{figure}

 \cref{fig:vsf_vef} shows the VSF and the VEF for each catalogue. For
each finder, the working sample is defined by applying a lower radius cut at the
VSF peak: the VSF rises steeply toward small radii and falls off at large radii,
and the region below the peak is excluded from the subsequent analysis as the
decreasing counts there reflect shot noise from unresolved small-scale structure.

The VSF shows differences among finders in profile shape, size range, and void
counts. In terms of shape, \pylians{}, \sparkling{} and \zobovdelta{} follow a
similar declining trend; \popcorn{} and \revolvervoxelvoxel{} present a comparable
profile to each other; \zobov{} displays a markedly distinct distribution. The
size range covered by each catalogue also differs: from the narrowest to the
broadest, \zobovdelta{} covers the smallest sizes, followed by the overlapping
distributions of \sparkling{} and \pylians{}, then \popcorn{}, then
\revolvervoxelvoxel{} extending to $\sim 80\,\hmpc{}$, and finally \zobov{} reaching
$\sim 150\,\hmpc{}$. Regarding counts, \zobovdelta{} yields the fewest voids at
all sizes. \pylians{} and \sparkling{} record the
highest counts in the $20$--$30\,\hmpc{}$ range, while \revolvervoxelvoxel{} produces
the largest number of voids above $30\,\hmpc{}$.

The VEF (right panel of \cref  {fig:vsf_vef}) shows the distribution of
\denv{} values across each catalogue. All finders produce distributions that span
from negative to positive \denv{} values. The peak of the distributions is skewed towards negative values for all catalogues. Some pairs of finders show similar abundances of evolutionary modes: \popcorn{} and \sparkling{} produce nearly superimposed $\Delta_{\rm env}$ abundance curves over $\Delta_\mathrm{env} \in [-0.5,\, 0.3]$, with differences appearing only in the positive tail. Similarly, \pylians{} and \revolvervoxelvoxel{} present comparable distributions in the range $\Delta_\mathrm{env} \in [-0.6,\, 0.2]$, though their curves are not as tightly superimposed. The behaviour of the VEF curves at negative $\Delta_{\rm env}$ values follows similar trends, with the only outlier being \zobovdelta{}; \zobov{} follows a trend similar to the other finders but with lower counts.

\begin{figure}
    \centering
    \includegraphics[width=1.0\linewidth]{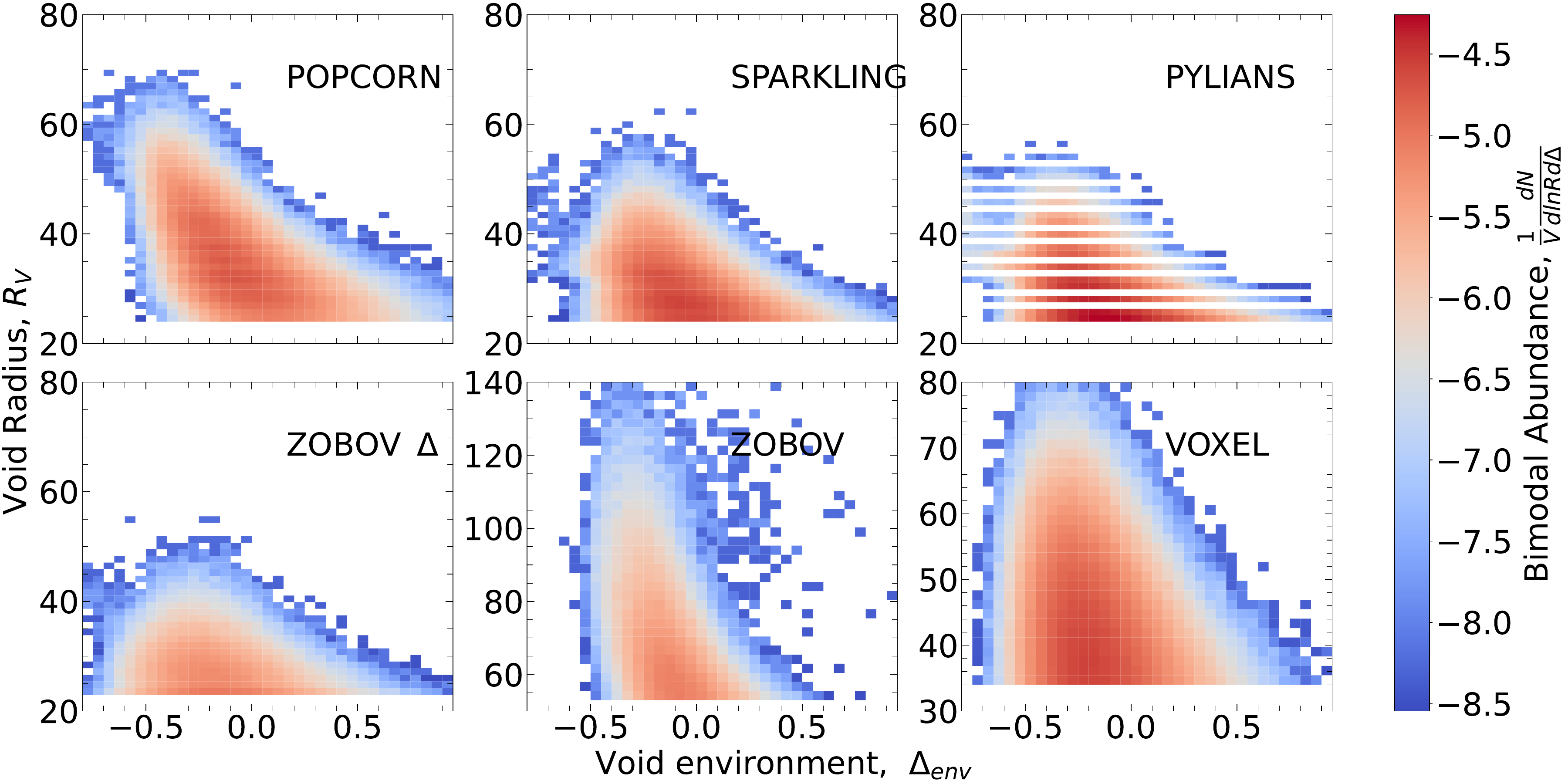}
    \caption{Joint $R_{\rm V}$ ($y$-axis, $\hmpc$) vs $\Delta_{\rm env}$ ($x$-axis) distribution for each VF catalogue. Colour scale: number of voids per cell. The $y$-axis range for \zobov{} is extended.}
    \label{fig:env_map}
\end{figure}

 \cref    {fig:env_map} shows the joint distribution of void radius \rv{} and
\denv{} for each catalogue. The 2D maps display where each catalogue's void
population is concentrated across the size--environment plane.

\subsection{Classical size-based stacking}
\label{subsec:classical_size_stacking}

\begin{figure} \centering
    \includegraphics[width=1.0\linewidth]{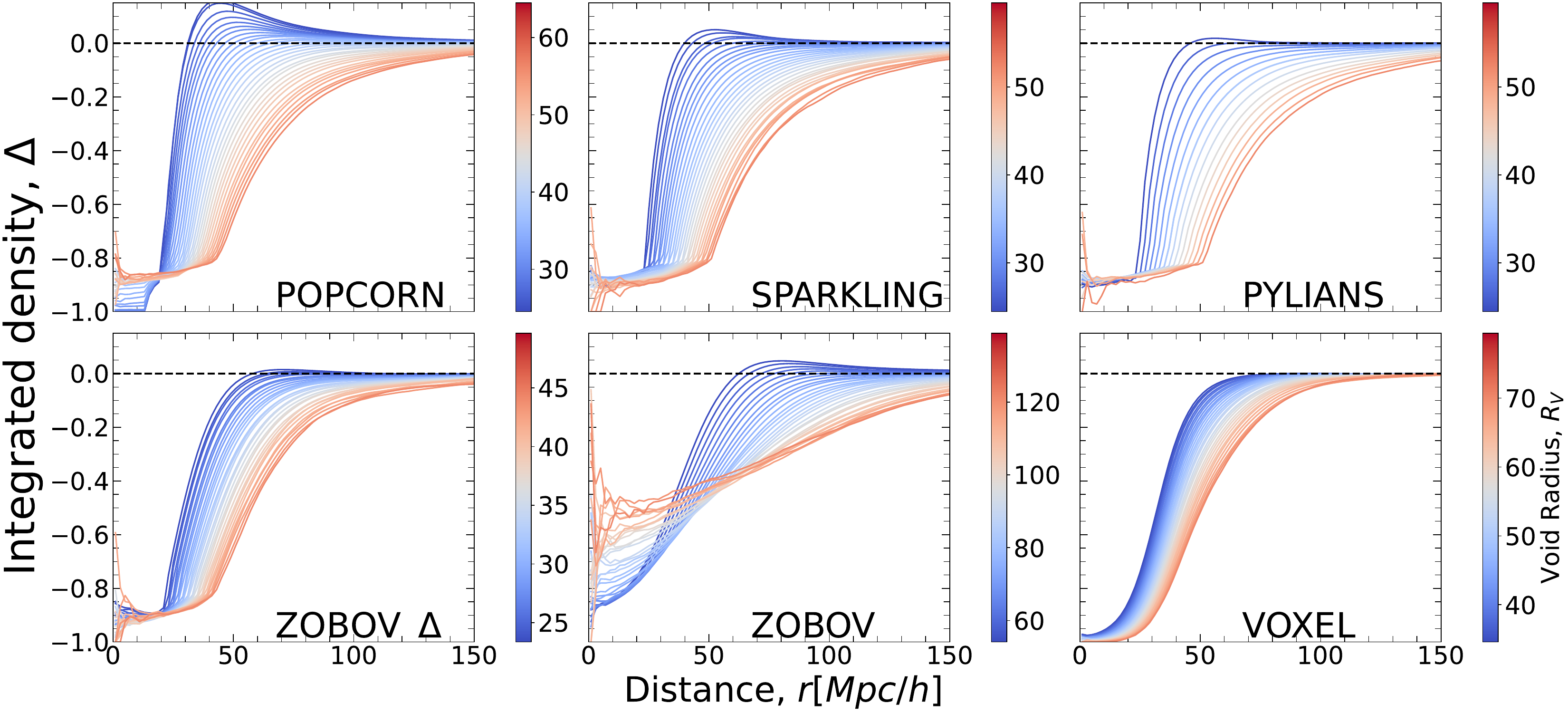}
    \caption{Stacked integrated density contrast $\Delta(r)$ profiles for each VF catalogue. Colour bar: void radius ($\hmpc$).}
    \label{fig:rad_integrated_dens}
\end{figure}

\begin{figure} \centering
    \includegraphics[width=1.0\linewidth]{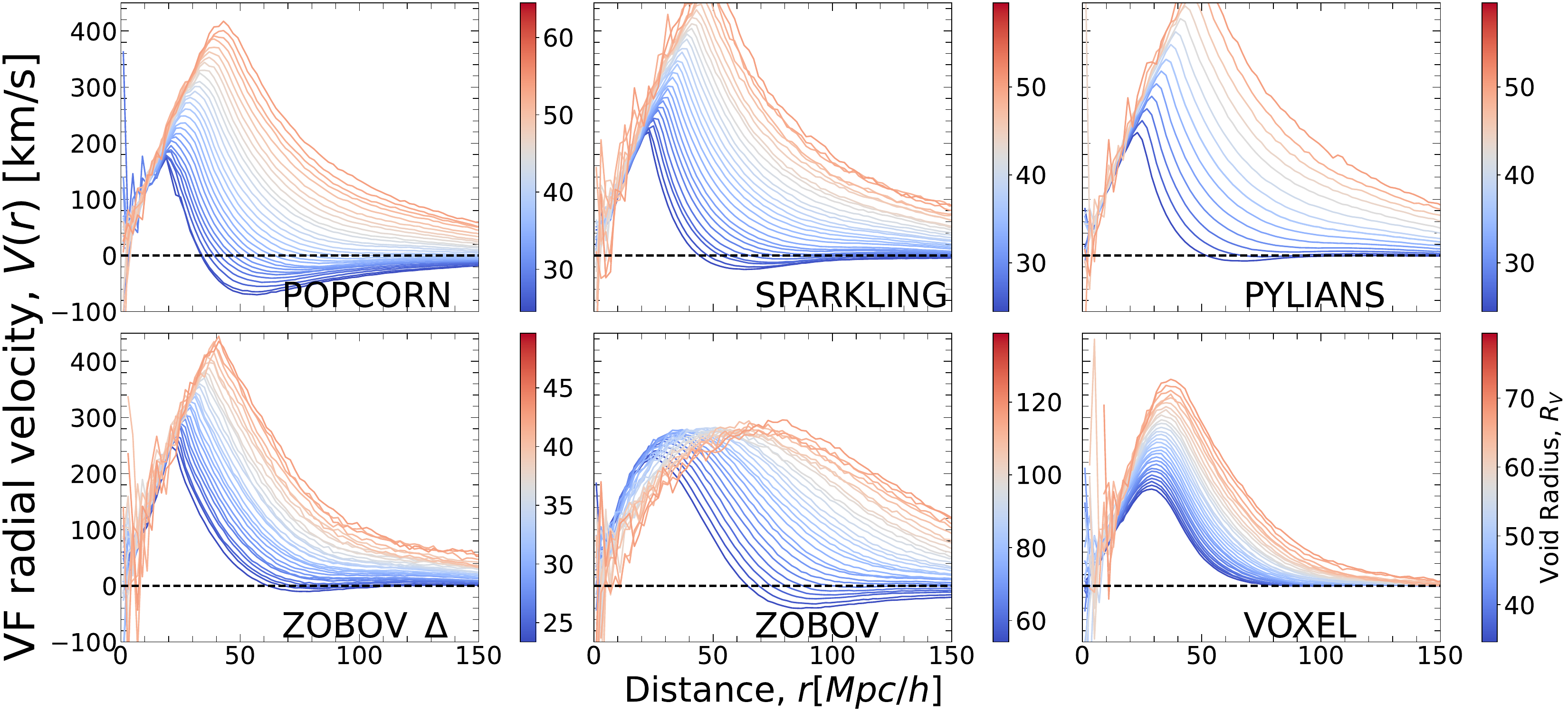}
    \caption{Stacked radial velocity $v_r(r)$ profiles for each VF catalogue. Colour bar: void radius ($\hmpc$).}
    \label{fig:rad_velocity}
\end{figure}

\begin{figure} \centering
    \includegraphics[width=1.0\linewidth]{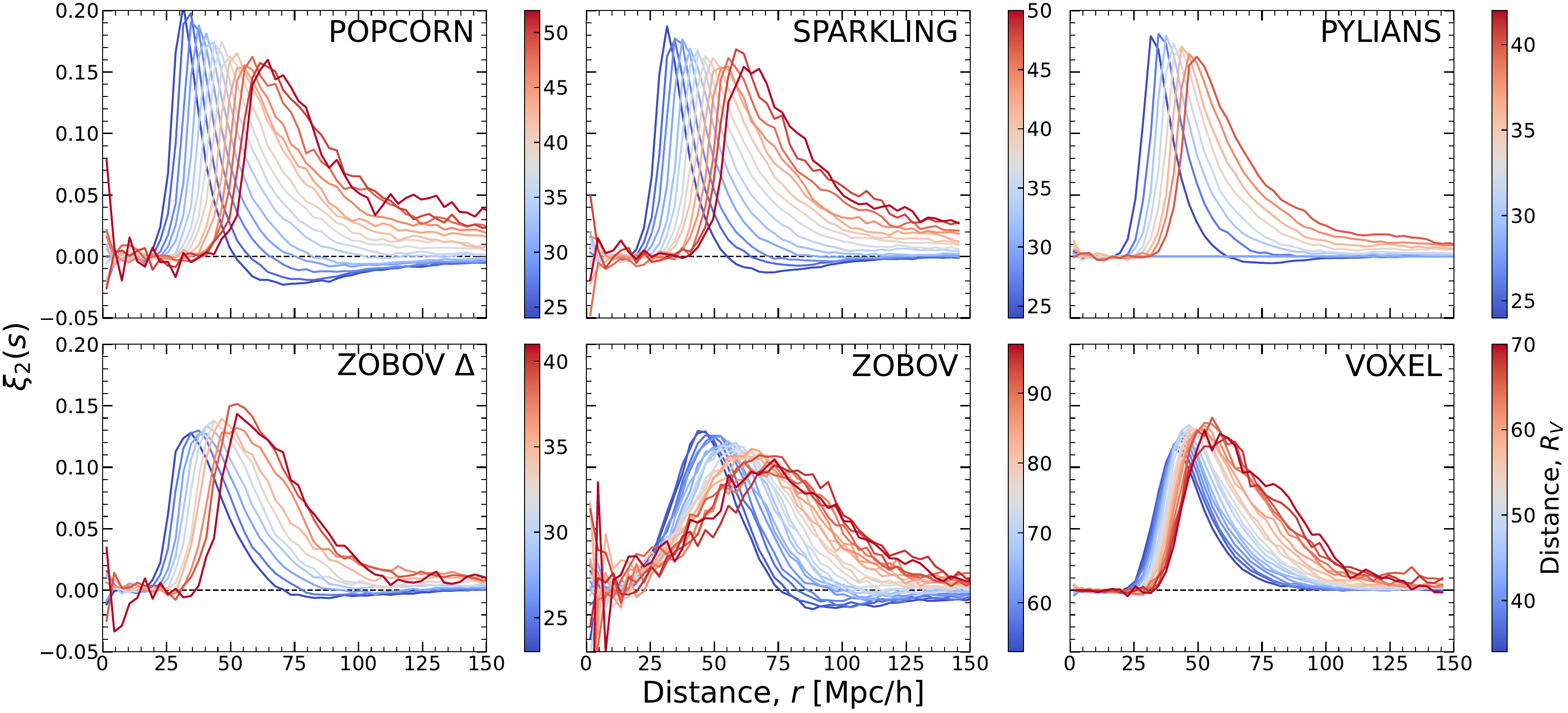}
    \caption{Stacked quadrupole moment profiles for each VF catalogue. Colour bar: void radius ($\hmpc$); only the best-quality (lowest-noise) samples shown.}
    \label{fig:rad_quad}
\end{figure}

 \cref    {fig:rad_integrated_dens}-- \cref{fig:rad_quad} present the stacked
profiles obtained through conventional size-based stacking, where voids are
grouped in bins such that the radii of stacked objects differ by at most
$2\,\hmpc{}$.

The integrated density profiles (\cref  {fig:rad_integrated_dens}) show that
\popcorn{}, \sparkling{} and \pylians{} produce similar profile shapes across
size bins. Overcompensation ($\Delta > 0$) is clearly visible in the smallest-radius bins of
\popcorn{}, \sparkling{} and \zobov{}, is only marginally present for \pylians{}
and \zobovdelta{}, and is entirely absent for \revolvervoxelvoxel{}. Within the
\zobov{} catalogue, some stacked profiles attain integrated density values as
high as $\Delta \sim -0.5$, corresponding to the population of coreless voids
discussed in
 \cref  {subsec:the_void_as_a_collection_of_environments}.

The void-frame radial velocity profiles (\cref  {fig:rad_velocity}) show an
outflow region followed by an inflow region for \popcorn{}, \sparkling{},
\pylians{} and \zobov{}. This inflow signal is weak for \zobovdelta{} and absent
for \revolvervoxelvoxel{}.

The quadrupole profiles (\cref  {fig:rad_quad}) show a net expansion signal at
the core and outer regions for all finders. For \popcorn{}, \sparkling{},
\pylians{} and \zobov{}, the smallest-radius bins show a marginal tendency toward
negative values at the shell region. No such tendency is found for \revolvervoxelvoxel{}.

\subsection{Environment-based stacking}
\label{subsec:env_stacking}

The stacking presented in this section is performed using the \denv{} parameter as
the classification variable. The \denv{} property is computed by all void finders analysed
in this work, making it a genuinely cross-algorithm statistic and a natural
candidate for a unified stacking scheme. 

The motivation for environment-based stacking is illustrated in
\cref{fig:info_evo} (see \cref{sec:appendix_profiles}): within narrow radius bins,
individual void profiles already span the full evolutionary spectrum --- from
monotonically rising \viv{} profiles to pronounced overcompensation reaching
$\Delta \gtrsim 0.5$ --- demonstrating that radius alone is insufficient to determine
evolutionary state and that environment-based stacking offers markedly superior
discriminating power over conventional radial binning.

\begin{figure} \centering
    \includegraphics[width=1.0\linewidth]{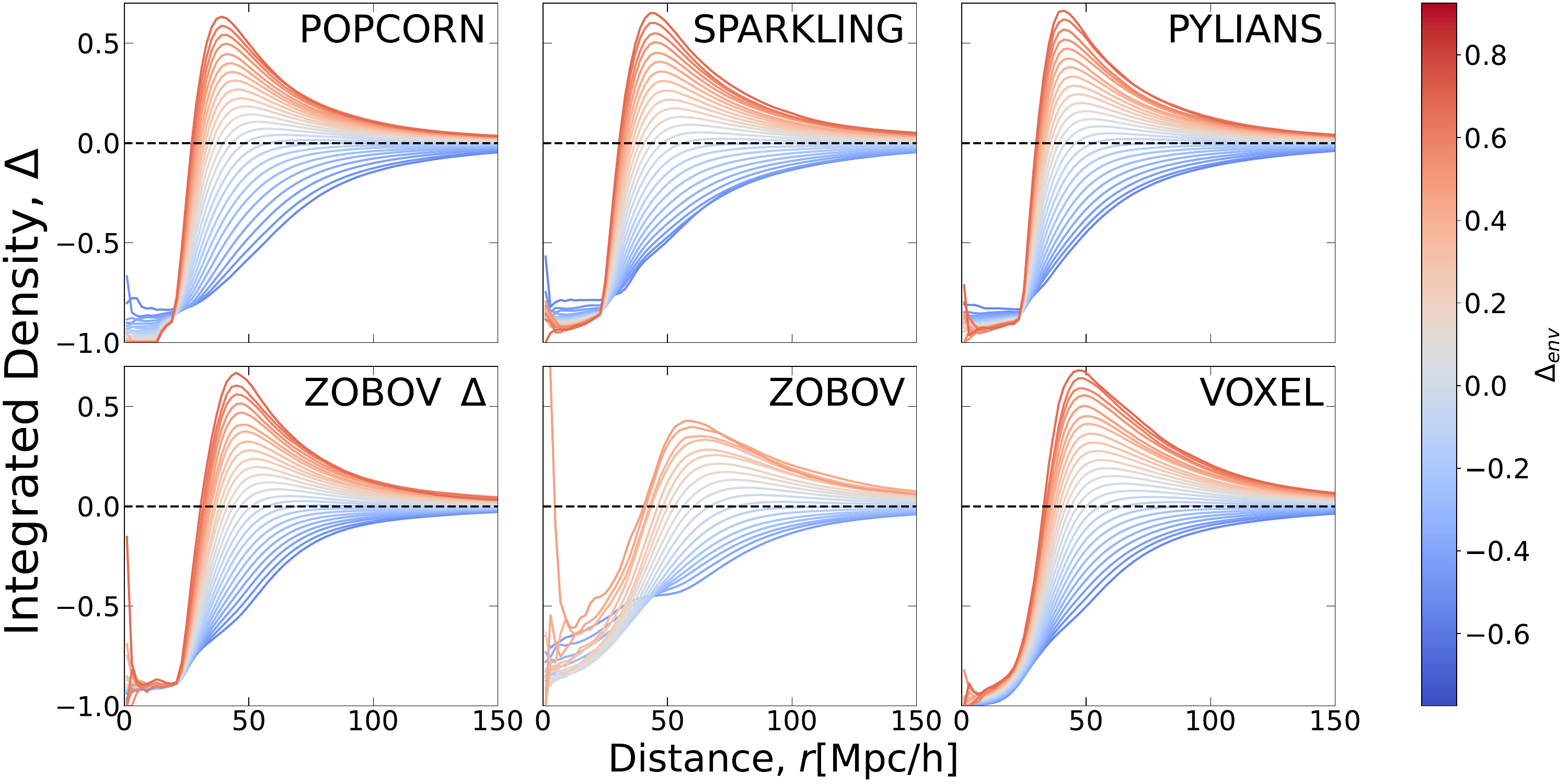}
    \caption{\denv{}-stacked integrated density contrast $\Delta(r)$ profiles for each VF catalogue. Colour bar: $\Delta_{\rm env}$ (blue: underdense; red: overdense).}
    \label{fig:dens_integrated_dens}
\end{figure}

\begin{figure} \centering
    \includegraphics[width=1.0\linewidth]{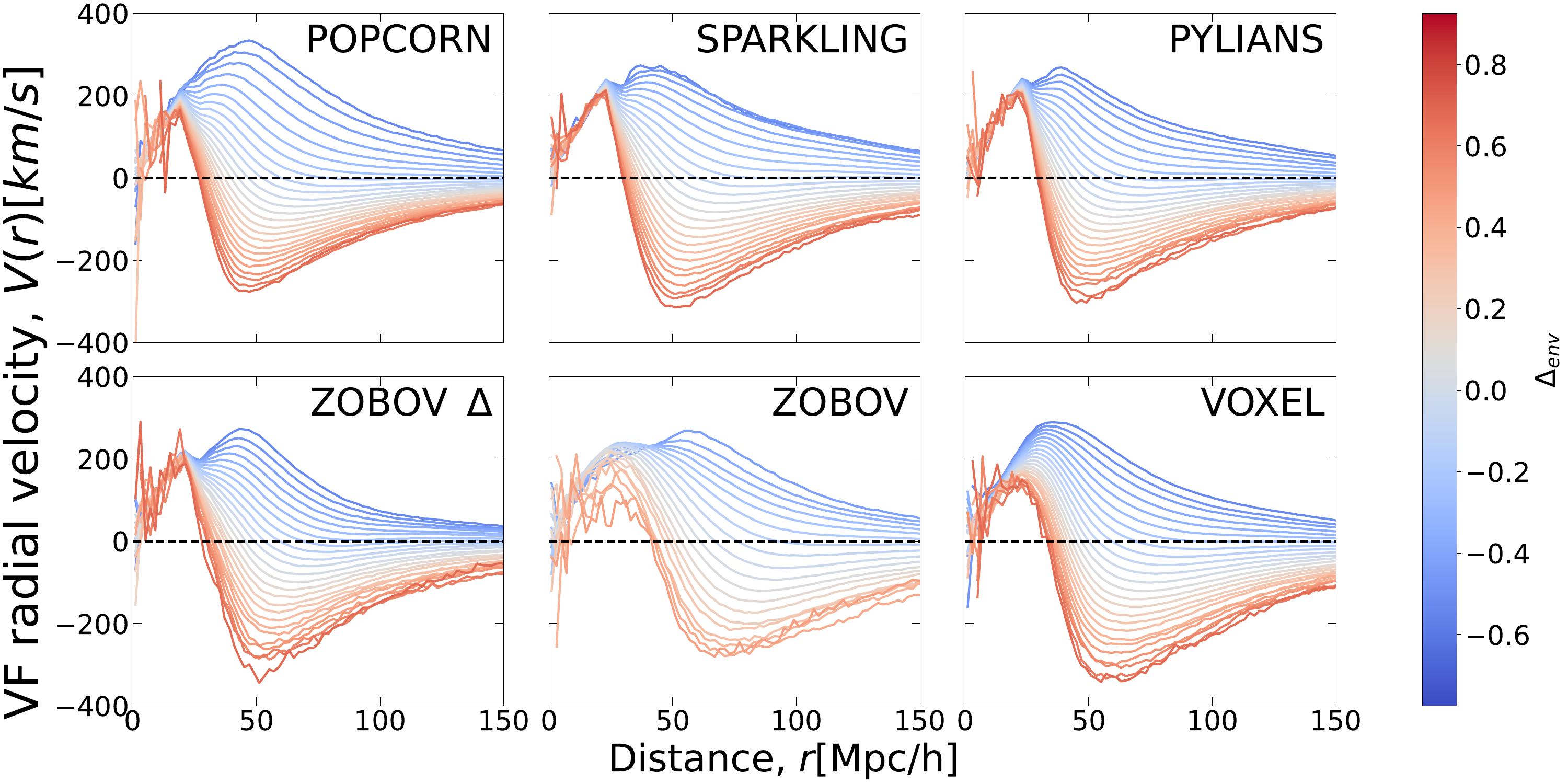}
    \caption{\denv{}-stacked radial velocity $v_r(r)$ profiles for each VF catalogue. Colour bar: $\Delta_{\rm env}$ (blue: underdense; red: overdense).}
    \label{fig:dens_velocity}
\end{figure}

\begin{figure}
    \centering
    \includegraphics[width=1.0\linewidth]{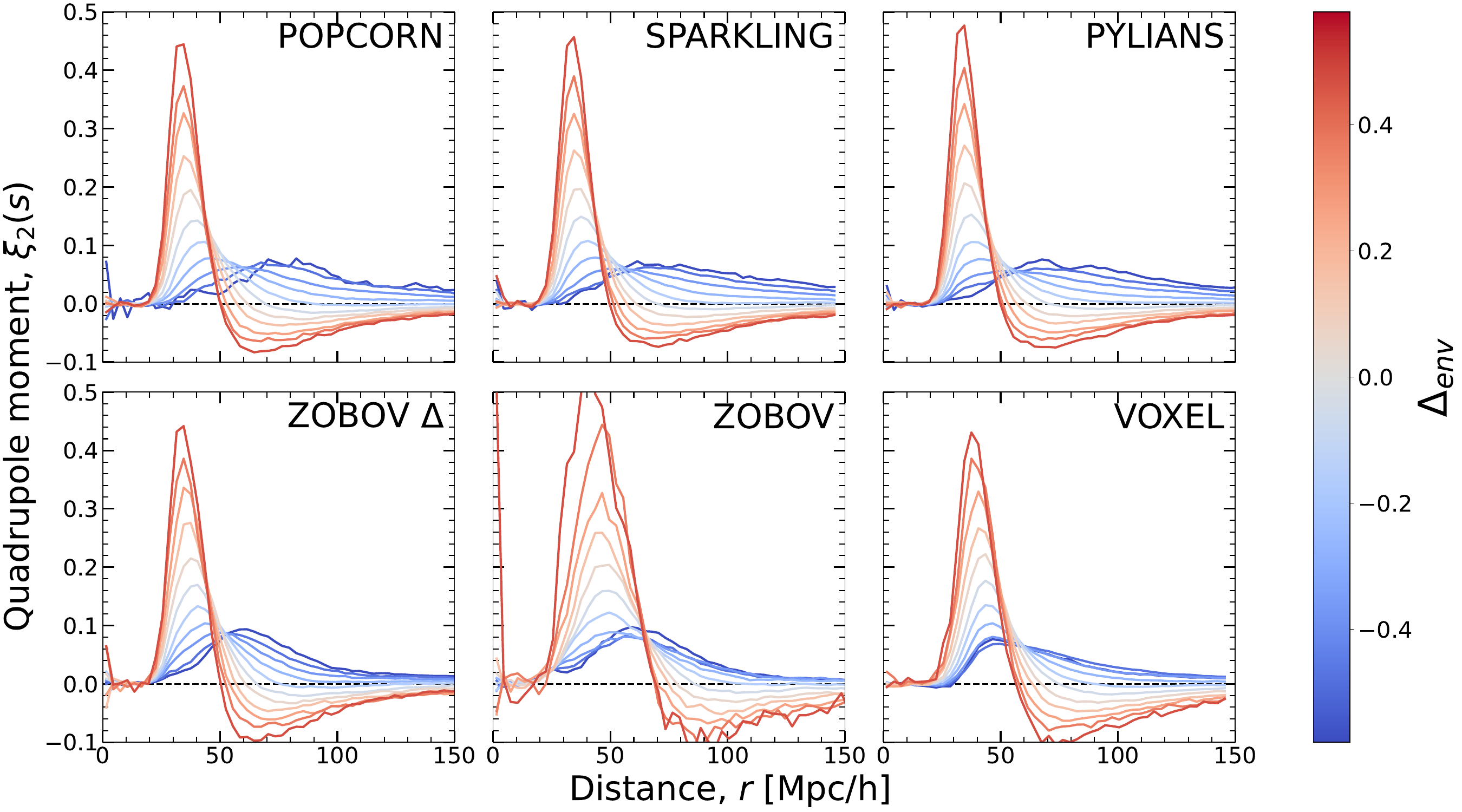}
    \caption{\denv{}-stacked quadrupole moment profiles for each VF catalogue. Colour bar: $\Delta_{\rm env}$ (blue: underdense; red: overdense).}
    \label{fig:dens_quad}
\end{figure}

 \cref   {fig:dens_integrated_dens}--\cref{fig:dens_quad} show the profiles
obtained when voids are stacked by their \denv{} parameter. The \denv{} is computed using \dthr{} $=-0.8$ and $b_w = 0.1$, scanning the range $[-0.8, 1.0]$ to locate the entropy maximum; voids are then classified at that characteristic scale. To estimate the position of the entropy maximum, we employed voids drawn from 10 randomly selected simulation realisations; the remaining realisations are used for the profile stacking itself. To construct the \denv{}-stacked profiles, we grouped voids whose \denv{} values differ by at most 0.05 on real catalogues and 0.1 on redshift catalogues to attain a clean signal of the quadrupoles.

The integrated density profiles (\cref  {fig:dens_integrated_dens}) span the
full range of \denv{} values. Profiles corresponding to the most underdense
environments ($\denv{} \ll 0$, blue) approach the mean density at large radii
with no overcompensation (i.e.\ $\Delta$ remaining negative throughout). Profiles corresponding to the most overdense
environments ($\denv{} \gg 0$, red) display prominent overcompensation, reaching
$\Delta \gtrsim 0.5$, substantially higher than the $\Delta \sim 0.2$ attained
in the radially stacked profiles of
 \cref  {subsec:classical_size_stacking}. Between these extremes, a
continuous transition from R-type to S-type profiles is observed. The profiles
are consistent across all finders, with the exception of \zobov{}; the
\zobovdelta{} catalogue shows profiles consistent with the remaining finders.

The void-frame velocity profiles (\cref  {fig:dens_velocity}) show an inflow
region that is clearly resolved for overdense environments, with its amplitude
increasing monotonically with \denv{}.

The quadrupole profiles (\cref  {fig:dens_quad}) show that voids in overdense
environments exhibit a pronounced expansion signal followed by a contraction
signal, while voids in underdense environments show a weak positive signal
throughout. This behaviour is present across all finders.

%%%%%%%%%%%%%%%%%%%%%%%%%%%%%%%%%%%%%%%%%%%%%%%%%%%%%%%%%%%%%%%%%%%%%%%%%%%%%%%%%%%%%%%%%%%%%%%%%%%%%%%%%%%%%%%%%%%%%%%%%%%%
% %%%%%%%%%%%%%%%%%%%%%%%%%%%%%%%%%%%%%%%%%%%%%%%%%%%%%%%%%%%%%%%%%%%%%%%%%%%%%%%%%%%%%%%%%%%%%%%%%%%%%%%%%%%%%%%%%%%%%%%%%%%%

\section{Discussion}
\label{sec:discussion}

The results presented in \cref  {sec:results} address two central questions:
whether the biases introduced by void finders, in particular the radius
assignment, obscure evolutionary information; and whether \denv{} is capable of
recovering evolutionary signals across all finders within the coherent void
definition framework established in the preceding sections.

\subsection{Size bias in radial stacking}
\label{subsec:size_bias_in_radial_stacking}

The radial stacking results demonstrate that the radius assigned by each void
finder introduces a systematic bias that dilutes the evolutionary signal. 

Evidence for this is provided by both
 \cref    {fig:info_evo} and \cref    {fig:env_map}.
 \cref    {fig:info_evo} shows directly that within any
given radius interval, individual void profiles span the full evolutionary
spectrum — from the monotonically rising \viv{} behaviour to the
pronounced overcompensation of \vic{} objects. \cref    {fig:env_map}
confirms this quantitatively: at any fixed $R_V$, the void population
is distributed across a broad range of $\denv{}$ values, consistent
with the evolutionary modes described by
\citet{ceccarelli_clues_2013}, \citet{paz_clues_2013} and \citet{hamaus2014universal}
for the integrated-density finders and \zobov{}, respectively.

Other clear illustration is \revolvervoxelvoxel{}: its size-based stacked profiles show
no infall region and no overcompensation in the integrated density profile, which in isolation might suggest that
this finder detects exclusively \viv{} objects. When voids are instead
grouped by \denv{}, however, the full spectrum of evolutionary modes is
recovered, including a prominent \vic{} signature. By averaging over voids
in different evolutionary states within each size bin, radial stacking suppresses
the very signal it is meant to reveal.

Notwithstanding this limitation, the differences between size-stacked profiles at
different radii do reflect the trend reported by \citet{ceccarelli_clues_2013}
and \citet{hamaus2014universal}: smaller voids tend to be more \vic{},
while larger voids tend to be \viv{}. This trend is visible across all
finders, although it is partly obscured by the size bias.

In this context, \popcorn{} stands out as the finder that best preserves
evolutionary information even under radial stacking: it shows the most distinct
overcompensation signal and infall region among small-radius bins, and the clearest
quadrupole signature. An explanation for this behaviour is found in the joint
distribution of \cref  {fig:env_map}: for \popcorn{}, the void population at
small sizes is distributed across both negative and positive \denv{} values,
with the \vic{} population being at least as abundant as the \viv{} population.
This balanced composition provides sufficient contrast for evolutionary signals
to remain visible even when voids are grouped by size. In contrast,
\revolvervoxelvoxel{} shows a strongly negative-\denv{}-dominated population at all
sizes, with \viv{} counts substantially exceeding those for \vic{}
modes, as reflected in the colour scale of \cref  {fig:env_map}; this large
imbalance between populations dilutes the evolutionary contrast within each
radial bin. More generally, the visibility of evolutionary mode signatures under
radial stacking appears to be linked to the degree of balance between
\viv{} and \vic{} populations at small radii: when one mode dominates in both frequency and counts, the signal from the other
is suppressed.

\subsection{Recovery of evolutionary signals with \denv{} stacking}
\label{subsec:recovery_of_evolutionary_signals_with_delta_env_stacking}

The \denv{}-stacked profiles show an important enhancement of all evolutionary
signals relative to radial stacking. The overcompensation signal in the integrated density
profiles, which barely reaches $\Delta \sim 0.2$ under radial stacking, reaches
and comfortably exceeds $\Delta \sim 0.5$ when voids are grouped by \denv{}. The
physical behaviours of the two modes are cleanly recovered: \viv{} (R-type)
profiles approach the mean density asymptotically from below, accompanied by high
positive outflow velocities that decline toward the mean; \vic{} (S-type)
profiles display prominent overcompensation and a clear infall region in the
outer zone. Between these extremes, a smooth and continuous transition is observed
across all \denv{} bins.

The quadrupole profiles further confirm this picture. Void-in-cloud modes exhibit
a pronounced expansion signal in the inner region followed by a contraction signal
at the shell. This contraction is not visible in classical stacking, where the
multipole contributions from different evolutionary modes cancel when the full
sample is mixed within each size bin. Grouping by \denv{} isolates the two
behaviours and their intermediate states, making this contraction signal
measurable.

\subsection{Universality across finders}
\label{subsec:universality_across_finders}

Under \denv{} stacking, the stacked density profiles, velocity profiles, and
quadrupole moments converge to the same qualitative behaviour across all five
void finders, despite their fundamentally different centre-finding and
boundary-assignment strategies.  This convergence is the central result of the
present work: it demonstrates that the \viv{} / \vic{} evolutionary dichotomy is
not an artefact of a particular detection algorithm but a genuine physical
property of the cosmic void population that any finder can recover once voids
are classified by their integrated density profile.

The convergence is further supported by the individual profiles shown in
 \cref  {fig:info_evo}.  Within a narrow size interval, the full
evolutionary spectrum --- from monotonically rising \viv{} profiles to
the pronounced overcompensation of \vic{} objects --- is present in every
catalogue without exception.  The fact that these populations can be separated
and that, once separated, their stacked signatures agree across finders
constitutes direct empirical evidence that the underlying physical signal is
finder-independent.

\zobov{} is not an exception to this picture.  Its native catalogue deviates
from the remaining finders, but this deviation is caused by the extension bias
and coreless voids discussed in
 \cref  {subsec:the_zobov_case_and_the_shot_noise_criterion} (\cref{sec:appendix_zobov}), not by a
physical difference in the void population.  The \zobovdelta{} catalogue, which
corrects both effects by restricting the sample to objects whose integrated
density profiles reach $\dthr{}$ and reassigning their radii to $\rdelta{}$,
recovers profiles fully consistent with the other catalogues at every
evolutionary state.  This confirms that the evolutionary information is
preserved in the \zobov{} centres and that the deviation is entirely
attributable to the size assignment.

The same universality is in fact achieved for the size assignment through
$R_\Delta$: by defining each void's radius as the distance at which its
integrated density profile first reaches $\Delta_{\rm thr}$, any finder's
catalogue can be brought onto a common size scale without reference to its
native boundary convention.  This is demonstrated directly by the
\zobovdelta{} construction, which reassigns the native watershed radii of
\zobov{} centres to $\rdelta{}$ and recovers profiles fully consistent with
those of the density-threshold finders.  Under \denv{} stacking the two
characterisations, evolutionary state and physical scale, decouple: voids of
very different $\rdelta{}$ can share the same \denv{} value, and conversely
voids of similar $\rdelta{}$ can span the full range of evolutionary states
(as shown in \cref{fig:env_map}), making the biparametric description
$(R_\Delta,\,\Delta_{\rm env})$ the natural, finder-independent coordinate
system for void analyses.

\subsection{The \zobov{} case and the shot noise criterion}
\label{subsec:the_zobov_case_and_the_shot_noise_criterion}

The \zobov{} catalogue constitutes a natural stress test for the
universality picture: its deviations from the remaining finders are caused by
extension bias and coreless voids --- both correctable biases --- not by
physical differences in the void population.  Applying the \zobovdelta{}
construction recovers full agreement across all evolutionary states.  A
detailed discussion of the \zobov{} case and the broader limitations of
finder-specific shot noise criteria is provided in \cref{sec:appendix_zobov}.

\subsection{VEF properties and cosmological implications}
\label{subsec:vef_properties_and_cosmological_implications}

The VEF distributions (\cref  {fig:vsf_vef}, right panel) show that the peak
of each catalogue's \denv{} distribution lies at negative values, indicating that
the majority of voids in every catalogue correspond to deeply underdense,
\viv{} objects. While all finders produce VEFs centred on negative \denv{},
the shapes and peak positions are not identical across catalogues.
\revolvervoxelvoxel{} and \pylians{} follow similar VEF profiles from their respective
maxima toward negative \denv{}, with comparable deviations toward positive values;
\sparkling{} and \popcorn{} likewise share a similar trend, although the peak
positions of the two pairs differ from one another. The two \zobov{}-based
catalogues display markedly distinct VEFs, both from each other and from the
integrated-density finders. Since the computation of \denv{} introduces no bias
beyond the choice of void centres, the similarity in VEF trend observed within
each pair may reflect a degree of convergence in their centre-finding algorithms.
The difference between \zobov{} and \zobovdelta{}, by contrast, is not
attributable to the centres --- which are shared between the two catalogues ---
but to the differing void populations that survive the shot noise selection in
each case.

The joint distributions of \cref  {fig:env_map} further reveal the trend
described by \citet{ceccarelli_clues_2013}: larger voids are preferentially
R-type (\viv{}) and smaller voids tend toward S-type (\vic{}). This
trend is most clearly exhibited by \popcorn{} and least clearly by
\revolvervoxelvoxel{}, consistent with the discussion of radial stacking results above.

The position of the VEF peak may carry cosmological information. According to the
excursion-set framework of \citet{sheth_hierarchy_2004}, void populations evolve
over time: \vic{} objects are progressively absorbed into larger structures
or eliminated through merging, shifting the overall population toward more
negative \denv{} values at later epochs. Whether the VEF peak position shows a
measurable redshift dependence is a natural avenue for future investigation.

These results establish a compact and physically complete biparametric description
of a cosmic void: the density-threshold radius $R_\Delta$, which encodes its
spatial extent on a finder-independent scale, and \denv{}, which encodes its
evolutionary state. Together they locate each void in the biparametric plane of
\cref{fig:env_map} and determine its full observational signature. As demonstrated
in \cref{subsec:env_stacking}, voids selected by \denv{} recover the complete
spectrum of stacked profiles consistently across all finders: \vic{} objects
display prominent overcompensation and coherent infall, while \viv{} objects
exhibit monotonically rising profiles and pure outflow, with a smooth and
continuous transition between the two extremes. The predictive power of this
biparametric description is considerable: given only $(R_\Delta,\,\Delta_{\rm env})$,
one can anticipate the morphology of the stacked integrated density profile, the
amplitude and sign of the radial velocity field, and the shape of the
redshift-space quadrupole, independently of the void-finding algorithm employed.

%%%%%%%%%%%%%%%%%%%%%%%%%%%%%%%%%%%%%%%%%%%%%%%%%%%%%%%%%%%%%%%%%%%%%%%%%%%%%%%%%%%%%%%%%%%%%%%%%%%%%%%%%%%%%%%%%%%%%%%%%%%%
%%%%%%%%%%%%%%%%%%%%%%%%%%%%%%%%%%%%%%%%%%%%%%%%%%%%%%%%%%%%%%%%%%%%%%%%%%%%%%%%%%%%%%%%%%%%%%%%%%%%%%%%%%%%%%%%%%%%%%%%%%%%

\section{Conclusions}
\label{sec:conclusions}

We have introduced an integrated density-based framework for characterising the evolutionary
environment of cosmic voids and applied it to a systematic comparison of six void
catalogues produced by five different void-finding algorithms. The central
quantity is $\Delta_\mathrm{env}$, a continuous parameter assigned to each void
by evaluating its normalised integrated density profile at the characteristic scale
$d_\mathrm{char}$, defined as the physical distance corresponding to the maximum
of the Shannon entropy curve $H(k)$. This scale marks the point at which the void
population simultaneously spans the broadest distribution of evolutionary states,
and is therefore the most informative distance at which to classify individual
voids. We demonstrated that $k_\mathrm{char}$, the dimensionless position of this
maximum, is stable with respect to both the number of void samples used to estimate
the entropy and the bin width $b_w$ employed for its discretisation, confirming
that the characteristic scale is an intrinsic property of the void ensemble rather
than an artefact of the discretisation.

The main conclusions of this work are the following.
\begin{itemize}
\item \textit{Environment-based stacking significantly enhances evolutionary signatures.}
Grouping voids by $\Delta_\mathrm{env}$ rather than by radius produces a marked
amplification of all evolutionary signals. The overcompensation signal in the integrated
density profiles reaches $\Delta \gtrsim 0.5$ under $\Delta_\mathrm{env}$
stacking, compared to only $\Delta \sim 0.2$ in radially stacked samples. The
physical behaviours of the two evolutionary modes are cleanly separated: R-type
(\viv{}) profiles approach the mean density asymptotically from below with
high outflow velocities, while S-type (\vic{}) profiles display prominent overcompensation and a clear infall region. A smooth and continuous transition
connects both extremes across all $\Delta_\mathrm{env}$ bins. The quadrupole
profiles further confirm this picture, revealing a contraction signal at the shell
of \vic{} objects that is suppressed in classical radial stacking due to
mode mixing.

\item \textit{The evolutionary signature is universal across void finders.} When voids
are classified by $\Delta_\mathrm{env}$, all finders produce stacked profiles with
the same qualitative behaviour at each evolutionary state, regardless of
differences in size definition or detection algorithm. This convergence establishes
that the void environment is a physical property of the cosmic web that can be
recovered from any void catalogue, and that the discrepancies observed under
radial stacking reflect differences in size assignment rather than differences in
the underlying void physics. The remaining finder-to-finder differences under
$\Delta_\mathrm{env}$ stacking are attributable to differences in centre-finding.

\item \textit{Void size stacking introduces a systematic bias that dilutes evolutionary
information.} The bias arises because voids of similar size can occupy very
different evolutionary states, and averaging over them within a bin suppresses
the contrasting signals of \viv{} and \vic{} objects. The severity of this
dilution depends on the composition of each finder's void population: finders with
a balanced mixture of \viv{} and \vic{} objects at small radii (such
as \popcorn{}) retain evolutionary signatures even under radial stacking, while
those dominated by a single mode (such as \revolvervoxelvoxel{}) do not. The
$\Delta_\mathrm{env}$ parameter resolves this ambiguity by providing a
classification that is independent of the void boundary definition.

\item \textit{The \zobov{} case highlights a broader limitation of finder-specific shot
noise criteria.} The \zobov{} catalogue can be though as a stress test for the picture presented in this work. It contains coreless voids whose integrated
density profiles do not reach the shell-crossing threshold; these objects deviate
from the universal behaviour observed in the other catalogues, but agreement is
fully recovered once they are removed and radii are reassigned via the common
density criterion (the \zobovdelta{} catalogue). This demonstrates that the size
assignment is a modifiable bias. More generally, the shot noise threshold currently
defined as the VSF peak of each individual finder is not a universal criterion: a
resolution limit derived from the framework itself — anchored to the integrated
density threshold $\Delta_\mathrm{thr}$ common to all catalogues — would provide
a physically motivated and finder-independent small-scale cut. Developing such a
criterion is left for future work.

\item \textit{The biparametric description $(R_\Delta,\,\Delta_{\rm env})$ provides a
compact, physically complete characterisation of a cosmic void.}
$R_\Delta$, the radius at which the integrated density profile first reaches
$\Delta_{\rm thr}$, encodes the void's spatial extent on the common,
finder-independent scale that the excursion-set void size function predicts;
$\Delta_{\rm env}$ encodes its evolutionary state.  Together they locate each
void in the biparametric plane and fully determine its observational signature:
given only $(R_\Delta,\,\Delta_{\rm env})$, one can anticipate the morphology
of the stacked integrated density profile, the amplitude and sign of the radial
velocity field, and the shape of the redshift-space quadrupole, independently
of the void-finding algorithm employed.  The true void abundance should
therefore be characterised in terms of these two variables rather than size
alone, and homogeneous stacked samples are obtained by grouping voids
simultaneously by $R_\Delta$ and $\Delta_{\rm env}$.

\item \textit{The \vftk{} provides a public, unified infrastructure for
multi-catalogue void analyses.} \vftk{} manages the complete void-finding pipeline
for several widely used algorithms through a common interface, and outputs void
catalogues in a unified representation that is independent of the specific finder.
This infrastructure enabled the systematic cross-comparison presented in this work
and is designed to accommodate additional void finders and analysis pipelines
without modification to the core framework.
\end{itemize}

Together, these results demonstrate that the void environment, characterised as a
continuous variable through the entropy-based framework introduced here, is a
robust and universal property of the cosmic void population. The combination of
$\Delta_\mathrm{env}$ stacking with the unified catalogue infrastructure of \vftk{}
provides a physically motivated and practically reproducible foundation for
future precision cosmological analyses with voids, including redshift-space
distortion measurements, weak lensing cross-correlations, and tests of modified
gravity.

%%%%%%%%%%%%%%%%%%%%%%%%%%%%%%%%%%%%%%%%%%%%%%%%%%%%%%%%%%%%%%%%%%%%%%%%%%%%%%%%%%%%%%%%%%%%%%%%%%%%%%%%%%%%%%%%%%%%%%%%%%%%

\begin{acknowledgements}

FB acknowledges support from a doctoral fellowship awarded by the Consejo 
Nacional de Investigaciones Científicas y Técnicas (CONICET), Argentina.

This paper has been partially supported by grants from CONICET 
(PIP~11220250100796CO), and from the Secretaría de Ciencia y Tecnología 
of the Universidad Nacional de Córdoba (SeCyT-UNC, Consolidar 
33620230100411CB), Argentina.

FB thanks the Max-Planck-Institut für extraterrestrische Physik (MPE) for 
their hospitality during a research visit in which part of this work was 
carried out.

This project has received funding from the European Union's 
HORIZON-MSCA-2021-SE-01 Research and Innovation Programme under the 
Marie Skłodowska-Curie grant agreement No.~101086388 (LACEGAL).

The computational resources used in this work were provided by 
UNC Supercómputo (CCAD), Universidad Nacional de Córdoba, Argentina, 
within the framework of the Programa Sistema Nacional de Infraestructuras 
de Investigación Científico-Tecnológica (SNIICTs).

CMC would like to specially thank Daniela Taborda and Martín Correa Taborda for their unconditional support.

\end{acknowledgements}

%%%%%%%%%%%%%%%%%%%%%%%%%%%%%%%%%%%%%%%%%%%%%%%%%%%%%%%%%%%%%%%%%%%%%%%%%%%%%%%%%%%%%%%%%%%%%%%%%%%%%%%%%%%%%%%%%%%%%%%%%%%%

\bibliographystyle{aa}
\bibliography{references}

@article{schuster2023voids,
    author       = {Schuster, Nico and Hamaus, Nico and Dolag, Klaus and Weller, Jochen},
    title        = {Why cosmic voids matter: nonlinear structure \& linear dynamics},
    journal      = {Journal of Cosmology and Astroparticle Physics},
    year         = {2023},
    volume       = {2023},
    number       = {5},
    pages        = {031},
    doi          = {10.1088/1475-7516/2023/05/031},
    archivePrefix = {arXiv},
    eprint       = {2210.02457},
    primaryClass = {astro-ph.CO}
}

@article{ceccarelli_sparkling_2016,
	title = {The sparkling {Universe}: a scenario for cosmic void motions},
	volume = {461},
	issn = {0035-8711, 1365-2966},
	shorttitle = {The sparkling {Universe}},
	url = {https://academic.oup.com/mnras/article-lookup/doi/10.1093/mnras/stw1524},
	doi = {10.1093/mnras/stw1524},
	language = {en},
	number = {4},
	urldate = {2025-12-15},
	journal = {Monthly Notices of the Royal Astronomical Society},
	author = {Ceccarelli, Laura and Ruiz, Andrés N. and Lares, Marcelo and Paz, Dante J. and Maldonado, Victoria E. and Luparello, Heliana E. and Garcia Lambas, Diego},
	month = oct,
	year = {2016},
	pages = {4013--4021},
}

@ARTICLE{lambas_sparkling_2016,
       author = {{Lambas}, Diego Garc{\'\i}a and {Lares}, Marcelo and {Ceccarelli}, Laura and {Ruiz}, Andr{\'e}s N. and {Paz}, Dante J. and {Maldonado}, Victoria E. and {Luparello}, Heliana E.},
        title = "{The sparkling Universe: the coherent motions of cosmic voids}",
      journal = {\mnras},
         year = 2016,
        month = jan,
       volume = {455},
       number = {1},
        pages = {L99-L103},
          doi = {10.1093/mnrasl/slv151},
archivePrefix = {arXiv},
       eprint = {1510.00712},
 primaryClass = {astro-ph.CO},
       adsurl = {https://ui.adsabs.harvard.edu/abs/2016MNRAS.455L..99L}
}

@article{davies2021optimal,
  author  = {Davies, Christopher T. and Paillas, Enrique and Cautun, Marius and Li, Baojiu},
  title   = {Optimal void finders in weak lensing maps},
  journal = {Monthly Notices of the Royal Astronomical Society},
  volume  = {500},
  number  = {2},
  pages   = {2417--2439},
  year    = {2021},
  doi     = {10.1093/mnras/staa3262}
}

@article{nadathur2019beyond,
  title={Beyond BAO: Improving cosmological constraints from BOSS data with measurement of the void-galaxy cross-correlation},
  author={Nadathur, Seshadri and Carter, Paul M and Percival, Will J and Winther, Hans A and Bautista, Julian E},
  journal={Physical Review D},
  volume={100},
  number={2},
  pages={023504},
  year={2019},
  publisher={APS}
}

@article{hamaus2017multipole,
  title={Multipole analysis of redshift-space distortions around cosmic voids},
  author={Hamaus, Nico and Cousinou, Marie-Claude and Pisani, Alice and Aubert, Marie and Escoffier, St{\'e}phanie and Weller, Jochen},
  journal={Journal of Cosmology and Astroparticle Physics},
  volume={2017},
  number={07},
  pages={014--014},
  year={2017}
}

@article{lares2017voids,
  title={Voids and superstructures: correlations and induced large-scale velocity flows},
  author={Lares, Marcelo and Luparello, Heliana E and Maldonado, Victoria and Ruiz, Andr{\'e}s N and Paz, Dante J and Ceccarelli, Laura and Garcia Lambas, Diego},
  journal={Monthly Notices of the Royal Astronomical Society},
  volume={470},
  number={1},
  pages={85--94},
  year={2017},
  publisher={Oxford University Press}
}

@article{hamaus2014universal,
  title={Universal density profile for cosmic voids},
  author={Hamaus, Nico and Sutter, PM and Wandelt, Benjamin D},
  journal={Physical review letters},
  volume={112},
  number={25},
  pages={251302},
  year={2014},
  publisher={APS}
}

@article{villaescusa2018pylians,
  title={Pylians: Python libraries for the analysis of numerical simulations},
  author={Villaescusa-Navarro, Francisco},
  journal={Astrophysics Source Code Library},
  pages={ascl--1811},
  year={2018}
}

@inproceedings{van2011cosmic,
  title={Cosmic Voids: structure, dynamics and galaxies},
  author={Van de Weygaert, Rien and Platen, Erwin},
  booktitle={International Journal of Modern Physics: Conference Series},
  volume={1},
  pages={41--66},
  year={2011},
  organization={World Scientific}
}

@article{pan2012cosmic,
  title={Cosmic voids in sloan digital sky survey data release 7},
  author={Pan, Danny C and Vogeley, Michael S and Hoyle, Fiona and Choi, Yun-Young and Park, Changbom},
  journal={Monthly Notices of the Royal Astronomical Society},
  volume={421},
  number={2},
  pages={926--934},
  year={2012},
  publisher={Blackwell Publishing Ltd Oxford, UK}
}

@article{colberg2008aspen,
  title={The Aspen--Amsterdam void finder comparison project},
  author={Colberg, J{\"o}rg M and Pearce, Frazer and Foster, Caroline and Platen, Erwin and Brunino, Riccardo and Neyrinck, Mark and Basilakos, Spyros and Fairall, Anthony and Feldman, Hume and Gottl{\"o}ber, Stefan and others},
  journal={Monthly Notices of the Royal Astronomical Society},
  volume={387},
  number={2},
  pages={933--944},
  year={2008},
  publisher={Blackwell Publishing Ltd Oxford, UK}
}

@article{neyrinck2008zobov,
  title={ZOBOV: a parameter-free void-finding algorithm},
  author={Neyrinck, Mark C},
  journal={Monthly notices of the royal astronomical society},
  volume={386},
  number={4},
  pages={2101--2109},
  year={2008},
  publisher={Blackwell Publishing Ltd Oxford, UK}
}

@article{paz2023guess,
  title={Guess the cheese flavour by the size of its holes: a cosmological test using the abundance of popcorn voids},
  author={Paz, Dante J and Correa, Carlos M and Gualpa, Sebasti{\'\i}n R and Ruiz, Andres N and Bederi{\'a}n, Carlos S and Gra{\~n}a, R Dario and Padilla, Nelson D},
  journal={Monthly Notices of the Royal Astronomical Society},
  volume={522},
  number={2},
  pages={2553--2569},
  year={2023},
  publisher={Oxford University Press}
}

@article{sutter2015vide,
  title={VIDE: the Void IDentification and Examination toolkit},
  author={Sutter, Paul M and Lavaux, Guilhem and Hamaus, Nico and Pisani, Alice and Wandelt, Benjamin D and Warren, M and Villaescusa-Navarro, Francisco and Zivick, Paul and Mao, Qingqing and Thompson, Benjamin B},
  journal={Astronomy and Computing},
  volume={9},
  pages={1--9},
  year={2015},
  publisher={Elsevier}
}

@article{jennings2013abundance,
  title={The abundance of voids and the excursion set formalism},
  author={Jennings, Elise and Li, Yin and Hu, Wayne},
  journal={Monthly Notices of the Royal Astronomical Society},
  volume={434},
  number={3},
  pages={2167--2181},
  year={2013},
  publisher={The Royal Astronomical Society}
}

@article{ronconi2017cosmological,
  title={Cosmological exploitation of cosmic void statistics-New numerical tools in the CosmoBolognaLib to extract cosmological constraints from the void size function},
  author={Ronconi, Tommaso and Marulli, Federico},
  journal={Astronomy \& Astrophysics},
  volume={607},
  pages={A24},
  year={2017},
  publisher={EDP Sciences}
}

@article{grieb_gaussian_2016,
	title = {Gaussian covariance matrices for anisotropic galaxy clustering measurements},
	volume = {457},
	issn = {0035-8711, 1365-2966},
	url = {https://academic.oup.com/mnras/article-lookup/doi/10.1093/mnras/stw065},
	doi = {10.1093/mnras/stw065},
	language = {en},
	number = {2},
	urldate = {2025-09-22},
	journal = {Monthly Notices of the Royal Astronomical Society},
	author = {Grieb, Jan Niklas and Sánchez, Ariel G. and Salazar-Albornoz, Salvador and Dalla Vecchia, Claudio},
	month = apr,
	year = {2016},
	pages = {1577--1592},
}

@article{ruiz_clues_2015,
	title = {Clues on void evolution – {III}. {Structure} and dynamics in void shells},
	volume = {448},
	issn = {1365-2966, 0035-8711},
	url = {http://academic.oup.com/mnras/article/448/2/1471/1049806/Clues-on-void-evolution-III-Structure-and-dynamics},
	doi = {10.1093/mnras/stv019},
	language = {en},
	number = {2},
	urldate = {2025-09-30},
	journal = {Monthly Notices of the Royal Astronomical Society},
	author = {Ruiz, Andrés N. and Paz, Dante J. and Lares, Marcelo and Luparello, Heliana E. and Ceccarelli, Laura and Lambas, Diego García},
	month = apr,
	year = {2015},
	pages = {1471--1482},
}

@article{sheth_hierarchy_2004,
	title = {A hierarchy of voids: much ado about nothing},
	volume = {350},
	issn = {00358711, 13652966},
	shorttitle = {A hierarchy of voids},
	url = {https://academic.oup.com/mnras/article-lookup/doi/10.1111/j.1365-2966.2004.07661.x},
	doi = {10.1111/j.1365-2966.2004.07661.x},
	language = {en},
	number = {2},
	urldate = {2025-09-27},
	journal = {Monthly Notices of the Royal Astronomical Society},
	author = {Sheth, Ravi K. and Van De Weygaert, Rien},
	month = may,
	year = {2004},
	pages = {517--538},
}

@article{ceccarelli_clues_2013,
	title = {Clues on void evolution – {I}. {Large}-scale galaxy distributions around voids},
	volume = {434},
	issn = {0035-8711, 1365-2966},
	url = {http://academic.oup.com/mnras/article/434/2/1435/1069060/Clues-on-void-evolution-I-Largescale-galaxy},
	doi = {10.1093/mnras/stt1097},
	language = {en},
	number = {2},
	urldate = {2025-09-27},
	journal = {Monthly Notices of the Royal Astronomical Society},
	author = {Ceccarelli, L. and Paz, D. and Lares, M. and Padilla, N. and Lambas, D. García},
	month = sep,
	year = {2013},
	pages = {1435--1442},
}

@article{correa2019non,
  title={Non-fiducial cosmological test from geometrical and dynamical distortions around voids},
  author={Correa, Carlos M and Paz, Dante J and Padilla, Nelson D and Ruiz, Andr{\'e}s N and Angulo, Ra{\'u}l E and S{\'a}nchez, Ariel G},
  journal={Monthly Notices of the Royal Astronomical Society},
  volume={485},
  number={4},
  pages={5761--5772},
  year={2019},
  publisher={Oxford University Press}
}

@article{paz_clues_2013,
	title = {Clues on void evolution {II}: {Measuring} density and velocity profiles on {SDSS} galaxy redshift space distortions},
	volume = {436},
	issn = {1365-2966, 0035-8711},
	shorttitle = {Clues on void evolution {II}},
	url = {http://arxiv.org/abs/1306.5799},
	doi = {10.1093/mnras/stt1836},
	number = {4},
	urldate = {2025-11-13},
	journal = {Monthly Notices of the Royal Astronomical Society},
	author = {Paz, Dante and Lares, Marcelo and Ceccarelli, Laura and Padilla, Nelson and Lambas, Diego García},
	month = dec,
	year = {2013},
	note = {arXiv:1306.5799 [astro-ph]},
	pages = {3480--3491},
}

@article{ghafour2025vega,
  title={VEGA: Voids idEntification using Genetic Algorithm},
  author={Ghafour, Parsa and Tavasoli, Saeed and Shojaei, Mohammad Reza},
  journal={arXiv preprint arXiv:2501.16431},
  year={2025}
}

@article{lavaux_precision_2010,
	title = {Precision cosmology with voids: definition, methods, dynamics},
	volume = {403},
	issn = {00358711, 13652966},
	shorttitle = {Precision cosmology with voids},
	url = {http://arxiv.org/abs/0906.4101},
	doi = {10.1111/j.1365-2966.2010.16197.x},
	number = {3},
	urldate = {2025-11-20},
	journal = {Monthly Notices of the Royal Astronomical Society},
	author = {Lavaux, Guilhem and Wandelt, Benjamin D.},
	month = apr,
	year = {2010},
	note = {arXiv:0906.4101 [astro-ph]},
	pages = {1392--1408},
}

@article{Beucher2018TheMA,
  title={The Morphological Approach to Segmentation: The Watershed Transformation},
  author={Serge Beucher and F. Meyer},
  journal={Mathematical Morphology in Image Processing},
  year={1993},
  url={https://api.semanticscholar.org/CorpusID:2165384}
}

@article{platen2007cosmic,
  title={A cosmic watershed: the WVF void detection technique},
  author={Platen, Erwin and Van De Weygaert, Rien and Jones, Bernard JT},
  journal={Monthly notices of the royal astronomical society},
  volume={380},
  number={2},
  pages={551--570},
  year={2007},
  publisher={The Royal Astronomical Society}
}

@software{2019ascl.soft07023N,
       author = {{Nadathur}, Seshadri and {Carter}, Paul M. and {Percival}, Will J. and {Winther}, Hans A. and {Bautista}, Julian E.},
        title = "{REVOLVER: REal-space VOid Locations from suVEy Reconstruction}",
 howpublished = {Astrophysics Source Code Library, record ascl:1907.023},
         year = 2019,
        month = jul,
          eid = {ascl:1907.023},
archivePrefix = {ascl},
       eprint = {1907.023},
       adsurl = {https://ui.adsabs.harvard.edu/abs/2019ascl.soft07023N}
}

@article{cautun_santiago-harvard-edinburgh-durham_2018,
	title = {The {Santiago}-{Harvard}-{Edinburgh}-{Durham} void comparison {I}: {SHEDding} light on chameleon gravity tests},
	volume = {476},
	issn = {0035-8711, 1365-2966},
	shorttitle = {The {Santiago}-{Harvard}-{Edinburgh}-{Durham} void comparison {I}},
	url = {http://arxiv.org/abs/1710.01730},
	doi = {10.1093/mnras/sty463},
	number = {3},
	urldate = {2025-12-15},
	journal = {Monthly Notices of the Royal Astronomical Society},
	author = {Cautun, Marius and Paillas, Enrique and Cai, Yan-Chuan and Bose, Sownak and Armijo, Joaquin and Li, Baojiu and Padilla, Nelson},
	month = may,
	year = {2018},
	note = {arXiv:1710.01730 [astro-ph]},
	pages = {3195--3217},
}

@article{paillas_santiago-harvard-edinburgh-durham_2019,
	title = {The {Santiago}-{Harvard}-{Edinburgh}-{Durham} void comparison {II}: unveiling the {Vainshtein} screening using weak lensing},
	volume = {484},
	issn = {0035-8711, 1365-2966},
	shorttitle = {The {Santiago}-{Harvard}-{Edinburgh}-{Durham} void comparison {II}},
	url = {http://arxiv.org/abs/1810.02864},
	doi = {10.1093/mnras/stz022},
	number = {1},
	urldate = {2025-12-15},
	journal = {Monthly Notices of the Royal Astronomical Society},
	author = {Paillas, Enrique and Cautun, Marius and Li, Baojiu and Cai, Yan-Chuan and Padilla, Nelson and Armijo, Joaquín and Bose, Sownak},
	month = mar,
	year = {2019},
	note = {arXiv:1810.02864 [astro-ph]},
	pages = {1149--1165},
}

@article{veyrat_comparison_2023,
	title = {A {Comparison} of {Void}-{Finding} {Algorithms} using {Crossing} {Numbers}},
	volume = {958},
	issn = {0004-637X, 1538-4357},
	url = {http://arxiv.org/abs/2302.05469},
	doi = {10.3847/1538-4357/acf4f5},
	number = {1},
	urldate = {2025-12-15},
	journal = {The Astrophysical Journal},
	author = {Veyrat, Dahlia and Douglass, Kelly A. and BenZvi, Segev},
	month = nov,
	year = {2023},
	note = {arXiv:2302.05469 [astro-ph]},
	pages = {59},
}

@article{douglass2022vast,
  title={VAST: the Void Analysis Software Toolkit},
  author={Douglass, Kelly A and Veyrat, Dahlia and O'Neill, Stephen W and BenZvi, Segev and Zaidouni, Fatima and Guzzetti, Michaela},
  journal={Journal of Open Source Software},
  volume={7},
  number={77},
  pages={4033},
  year={2022}
}

@article{radinovic_alcockpaczynski_2024,
	title = {Alcock–{Paczyński} effect on void-finding: {Implications} for void-galaxy cross-correlation modelling},
	volume = {691},
	copyright = {https://creativecommons.org/licenses/by/4.0},
	issn = {0004-6361, 1432-0746},
	shorttitle = {Alcock–{Paczyński} effect on void-finding},
	url = {https://www.aanda.org/10.1051/0004-6361/202451358},
	doi = {10.1051/0004-6361/202451358},
	language = {en},
	urldate = {2025-12-15},
	journal = {Astronomy \& Astrophysics},
	author = {Radinović, Slađana and Winther, Hans A. and Nadathur, Seshadri and Percival, Will J. and Paillas, Enrique and Sohrab Fraser, Tristan and Massara, Elena and Woodfinden, Alex},
	month = nov,
	year = {2024},
	pages = {A39},
}

@ARTICLE{ruiz_2019,
       author = {{Ruiz}, Andr{\'e}s N. and {Alfaro}, Ignacio G. and {Garcia Lambas}, Diego},
        title = "{Structure and dynamics in low-density regions: galaxy-galaxy correlations inside cosmic voids}",
      journal = {\mnras},
         year = 2019,
        month = mar,
       volume = {483},
       number = {3},
        pages = {4070-4079},
          doi = {10.1093/mnras/sty3443},
archivePrefix = {arXiv},
       eprint = {1812.05532},
 primaryClass = {astro-ph.CO},
       adsurl = {https://ui.adsabs.harvard.edu/abs/2019MNRAS.483.4070R}
}

@article{watts2022shannon,
  title={The Shannon entropy of a histogram},
  author={Watts, Stephen and Crow, Lisa},
  journal={arXiv preprint arXiv:2210.02848},
  year={2022}
}

@article{shannon1948mathematical,
  title={A mathematical theory of communication},
  author={Shannon, Claude Elwood},
  journal={The Bell system technical journal},
  volume={27},
  number={3},
  pages={379--423},
  year={1948},
  publisher={Nokia Bell Labs}
}

@book{peebles1980large,
    author    = {Peebles, P. J. E.},
    title     = {The Large-Scale Structure of the Universe},
    publisher = {Princeton University Press},
    year      = {1980},
    address   = {Princeton, NJ}
}

@article{contarini2026era,
  title={The era of precision cosmology with voids},
  author={Contarini, Sofia and Verza, Giovanni and Pisani, Alice},
  journal={The Astronomy and Astrophysics Review},
  volume={34},
  number={1},
  pages={1},
  year={2026},
  publisher={Springer}
}

@misc{sartori2026backintime,
    author = {Sartori, Simone and
              Contarini, Sofia and
              Sarpa, Elena and
              Degni, Giulia and
              Marulli, Federico and
              Escoffier, Stephanie and
              Moscardini, Lauro},
    title = {The Back-in-time Void Finder: dynamical identification of cosmic voids through optimal transport reconstruction},
    year = {2026},
    eprint = {2601.15378},
    archivePrefix = {arXiv},
    primaryClass = {astro-ph.CO},
    doi = {10.48550/arXiv.2601.15378},
    url = {https://arxiv.org/abs/2601.15378}
}

@article{monllor2025avism,
    author = {Monllor-Berbegal, {\'O}scar and
              Vall{\'e}s-P{\'e}rez, David and
              Planelles, Susana and
              Quilis, Vicent},
    title = {{AVISM}: Algorithm for Void Identification in co{SM}ology},
    journal = {Astronomy \& Astrophysics},
    volume = {704},
    pages = {A24},
    year = {2025},
    doi = {10.1051/0004-6361/202554513},
    archivePrefix = {arXiv},
    eprint = {2509.25329},
    primaryClass = {astro-ph.CO},
    url = {https://doi.org/10.1051/0004-6361/202554513}
}

@article{nadathur2017tracing,
    author = {Nadathur, Seshadri and
              Hotchkiss, Shaun and
              Crittenden, Robert},
    title = {Tracing the gravitational potential using cosmic voids},
    journal = {Monthly Notices of the Royal Astronomical Society},
    volume = {467},
    number = {4},
    pages = {4067--4079},
    year = {2017},
    doi = {10.1093/mnras/stx336},
    archivePrefix = {arXiv},
    eprint = {1610.08382},
    primaryClass = {astro-ph.CO},
    url = {https://doi.org/10.1093/mnras/stx336}
}

@article{Nadathur2015,
    author  = {Nadathur, Seshadri and Hotchkiss, Shaun},
    title   = {The Nature of Voids: I. Watershed Void Finders and Their Connection with Theoretical Models},
    journal = {Monthly Notices of the Royal Astronomical Society},
    volume  = {454},
    number  = {2},
    pages   = {2228--2241},
    year    = {2015},
    doi     = {10.1093/mnras/stv2131},
    eprint  = {1504.06510},
    archivePrefix = {arXiv},
    primaryClass  = {astro-ph.CO}
}

@article{Alfaro2026,
    author  = {Alfaro, Ignacio G. and
               Montero-Dorta, Antonio D. and
               Bustillos, Jorge F. and
               Paz, Dante J. and
               Ruiz, Andrés N. and
               Balaguera-Antolínez, Andrés and
               Sheth, Ravi K. and
               Rodriguez, Facundo and
               Soto-Suárez, Constanza A.},
    title   = {The Galaxy Bias Profile of Cosmic Voids: A Comparison of Void Finders},
    journal = {Astronomy \& Astrophysics},
    volume  = {711},
    pages   = {A267},
    year    = {2026},
    doi     = {10.1051/0004-6361/202659327},
    archivePrefix = {arXiv},
    eprint  = {2602.05117},
    primaryClass = {astro-ph.CO}
}

@ARTICLE{Findlay2026,
       author = {{Findlay}, Nathan and {Nadathur}, Seshadri},
        title = "{VERSUS: an excursion-set-inspired void-finder for the Stage-IV era}",
      journal = {\mnras},
         year = {2026},
        month = sep,
       volume = {551},
       number = {2},
          eid = {stag1425},
        pages = {stag1425},
          doi = {10.1093/mnras/stag1425},
       eprint = {2605.03779},
archivePrefix = {arXiv},
   primaryClass = {astro-ph.CO}
}
%\end{thebibliography}

\begin{appendix}

%% ───────────────────────────────────────────────────────────────────────────
\section{Void-finding algorithms}
\label{sec:appendix_algorithms}
%% ───────────────────────────────────────────────────────────────────────────

This appendix provides detailed descriptions of the void-finding
algorithm families and of the five finders used in this work, supporting the
taxonomy presented in \cref{subsec:void-finding_algorithms}. The parameters
adopted for each finder are listed in \cref{tab:void_finders}.

\begin{table*}
\caption{Void finders studied in this work, adopted parameters, and a brief
description of their meaning.}
\label{tab:void_finders}
\centering

\begin{tabular}{lll}
\hline\hline
VF & Parameters & Description \\
\hline

\popcorn{} &
\begin{tabular}[t]{l}
svf - minradius = 15 \\
popcorn - minradius = $10^{1.44}$ \\
densth = -0.8
\end{tabular}
&
\begin{tabular}[t]{l}
Minimum sphere radii\\
\popcorn{} shot noise radius\\
Density contrast threshold.
\end{tabular}
\\[0.2cm]

\sparkling{} &
\begin{tabular}[t]{l}
deltathreshold = -0.8
\end{tabular}
&
\begin{tabular}[t]{l}
Integrated density contrast threshold.
\end{tabular}
\\[0.2cm]

\pylians{} &
\begin{tabular}[t]{l}
radius = [0,60], step = 2 \\
threshold = -0.8
\end{tabular}
&
\begin{tabular}[t]{l}
Searched radius range; \\
density contrast threshold.
\end{tabular}
\\[0.2cm]

\zobov{} &
\begin{tabular}[t]{l}
density\_threshold = 0.2
\end{tabular}
&
\begin{tabular}[t]{l}
Maximum density allowed during \\
watershed growth in units of $\bar{\rho}$.
\end{tabular}
\\[0.2cm]

\revolvervoxelvoxel{} &
\begin{tabular}[t]{l}
min\_dens\_cut = 1.0
\end{tabular}
&
\begin{tabular}[t]{l}
Maximum allowed minimum void density \\
in units of $\overline{\rho}$.
\end{tabular}
\\

\hline
\end{tabular}

\end{table*}

Void finders are computational algorithms designed to identify,
delineate, and characterise underdense regions within the large-scale
distribution of matter. At an operational level, they process discrete
tracers — dark matter particles, haloes or galaxies — or reconstructed
continuous density fields to isolate spatial depressions and regions of
coherent mass outflow. While early algorithms relied primarily on geometric or
topological features of the Eulerian density field, modern approaches
increasingly incorporate dynamical information such as the velocity or
displacement-field divergence, as well as heuristic and machine-learning
optimisation methods. The algorithms can be grouped into four broad families
\citep{contarini2026era, lavaux_precision_2010, paz2023guess}.

\noindent\textbf{Topological and tessellation (watershed) methods.} This class
treats the density field as a continuous landscape and defines voids as basins
around local density minima. Local densities are estimated using Voronoi or
Delaunay tessellations (VTFE/DTFE), and a watershed transform \citep{Beucher2018TheMA} merges adjacent
cells into void regions. The primary example is \zobov{} \citep{neyrinck2008zobov},
which performs a Voronoi tessellation to identify density minima as initial core
cells. Tracers are assigned to these cores by following paths of increasingly
underdense neighbours, forming discrete zones. Adjacent zones are merged when the
ridge density between them falls below a linking threshold. Although \zobov{} is
often described as parameter-free, a maximum density threshold is required in
practice to prevent the entire volume from percolating into a single structure.
There are enhanced frameworks build on this foundation: \vide{} \citep{sutter2015vide}
extends the method to observational survey geometries and computes
volume-weighted barycentres, while \revolvervoxelvoxel{} \citep{2019ascl.soft07023N} in its
\texttt{ZOBOV} mode restricts voids to single watershed zones to prevent
spurious merging. Other examples in this family include the \texttt{Watershed Void
Finder} \citep[\texttt{WVF},][]{platen2007cosmic}, \texttt{V2}
\citep{douglass2022vast}, and \revolvervoxelvoxel{}. The latter differs in its
density representation: tracers are interpolated onto a regular grid and smoothed
with a Gaussian kernel whose characteristic scale is proportional to the mean
tracer separation $n^{-1/3}$; local minima of this smoothed field are then
identified and segmented by a watershed transform. The explicit smoothing scale
makes this approach sensitive to a physically motivated characteristic length,
altering the resulting topology relative to \zobov{}.

\noindent\textbf{Geometrical and integrated-density-threshold methods.} These
algorithms define voids as spheres, or unions of spheres, enclosing a
pre-defined integrated density contrast, typically $\Delta = -0.8$, in close
analogy with excursion-set theory. \sparkling{} \citep{ruiz_clues_2015,ruiz_2019} places
spherical top-hat filters centred on low-density seeds and grows them until the
enclosed $\Delta$ reaches the threshold. \popcorn{} \citep{paz2023guess}
generalises this approach by constructing free-form voids from the union of
maximum-volume spheres sharing a common integrated-density threshold, removing
the spherical constraint and reducing void fragmentation. The \pylians{} void
finder \citep{villaescusa2018pylians} evaluates $\Delta$ over a Gaussian-smoothed
continuous density field for a discrete set of window radii, assigning each
voxel to the radius at which the threshold is first reached.
\texttt{VERSUS} \citep{Findlay2026} extends \pylians{} by replacing
the Gaussian smoothing kernel with a spherical top-hat filter via
fast Fourier transforms, in direct analogy with the excursion-set
formalism, and by introducing a density-ranked merging step: candidate
centres are sorted by their seed-cell density from most to least
underdense, and a candidate whose sphere overlaps sufficiently with
an already-identified void is absorbed by the parent with the deepest
seed-cell underdensity, with the effective radius recomputed from
their combined volume. The mesh cell size governing the density
estimate is bounded from above by the minimum void radius sought
and from below by the mean tracer separation $\bar{n}^{-1/3}$,
below which shot noise degrades the field reconstruction.

\noindent\textbf{Dynamical void finders.} Rather than relying solely on the
static density field, these finders define void boundaries through the
kinematics of matter. The \texttt{Back-in-Time Void Finder} 
\citep[\texttt{BitVF,}][]{sartori2026backintime} uses a discrete optimal-transport algorithm to
reconstruct the backward displacement field and computes its divergence on a
three-dimensional voxel grid via Gauss's theorem. Because the displacement field
is traced back toward previous states, voids correspond to
regions of negative divergence — representing backward contraction and forward
expansion — and a watershed segmentation is applied to these basins. Other
dynamical finders include \texttt{DIVA} \citep{lavaux_precision_2010}, which
uses orbit reconstruction, and \texttt{AVISM} \citep{monllor2025avism}, which
combines density contrast thresholds ($\delta < -0.6$) with a positive Eulerian
velocity divergence criterion across nested cubic grid hierarchies.

\noindent\textbf{Heuristic, evolutionary, and machine-learning finders.} This
emerging class frames void detection as a multi-objective optimisation problem.
\texttt{VEGA} \citep{ghafour2025vega} combines Voronoi tessellation with a
genetic algorithm: candidate combinations of Voronoi cells are encoded as
chromosomes and evolved through crossover and mutation, with a fitness function
that evaluates enclosed volume, luminosity density contrast, and tracer
separation. This approach identifies optimal cell configurations without imposing
pre-defined geometries, enabling the detection of highly non-spherical voids.

%%%%%%%%%%%%%%%%%%%%%%%%%%%%%%%%%%%%%%%%%%%%%%%%%%%%%%%%%%%%%%%%%%%%%%%%%%%%%%%%%%%%%%%%%%%%%%%%%%%%%%%%%%%%%%%%%%%%%%%%%%%%

%% ───────────────────────────────────────────────────────────────────────────
\section{The \zobovdelta{} catalogue: construction and discussion}
\label{sec:appendix_zobov}
%% ───────────────────────────────────────────────────────────────────────────

This appendix presents the construction of the \zobovdelta{} catalogue
(supporting \cref{subsec:zobov-delta_catalogue}) and the detailed discussion of
the \zobov{} case and shot noise criteria (supporting
\cref{subsec:the_zobov_case_and_the_shot_noise_criterion}).

\subsection*{Construction of the \zobovdelta{} catalogue}

\citet{Nadathur2015} showed that watershed voids do not in general satisfy
the shell-crossing criterion that underlies the excursion-set framework. The
root cause is not the centre location, but the void \emph{extension}: the
watershed boundary is set by where adjacent zones merge, not by any density
criterion. As a result, watershed void boundaries systematically extend into
overdense ridge material, and the native \zobov{} effective radius $R_V$,
derived from the total volume of the constituent Voronoi cells, does not
correspond to a fixed value of $\Delta$.

Two approaches in the literature address this incompatibility.
\citet{ronconi2017cosmological} proposed a finder-agnostic cleaning procedure
that (i) removes voids whose central density exceeds the shell-crossing
threshold, (ii) rescales each surviving radius to the value at which the
enclosed density contrast matches the theoretical shell-crossing barrier
($\Delta_v \approx -2.71$ in the Einstein--de~Sitter limit), and (iii)
removes overlapping voids in order of decreasing central density. The
procedure also includes an optional step targeted at \zobov{}-like catalogues,
pruning voids whose density contrast does not exceed a multiple of the
Poisson-fluctuation level. \citet{nadathur2019beyond} took a different approach
by running \revolvervoxelvoxel{} in \zobov{} operating mode: each individual
Voronoi basin was treated as a distinct void without merging, and the effective
radius was derived from the enclosed Voronoi cell volume.

Within the framework of
\cref{sec:an_entropy-based_framework_for_void_environment_characterisation},
the extension bias makes the raw \zobov{} catalogue incompatible with the
density-threshold finders: both the profile normalisation and the entropy-based
classification require a common threshold radius $R_\Delta$ anchored to a fixed
$\Delta_{\rm thr}$. The integrated density profiles of \zobov{} objects reveal
two populations: objects whose profiles reach $\Delta_{\rm thr}$ host a genuine
underdense core and can be corrected by reassigning the radius to $R_\Delta$;
objects whose profiles never reach $\Delta_{\rm thr}$ --- the coreless voids ---
must be excluded. The \zobovdelta{} catalogue applies both corrections
simultaneously.

Our sphericisation procedure follows a strategy analogous to that of \sparkling{}:
it reconstructs the integrated
density profile from the surrounding tracer distribution using a nearest-neighbour
estimator, then locates $R_\Delta$ as the radius at which that profile crosses
$\Delta_{\rm thr}$. This makes the procedure fully finder-agnostic and consistent
with the common density criterion used by all other catalogues in this work.
For each void centre, the spherical density at the distance $r_k$ to the
$k$-th nearest neighbour is:
\begin{equation}
    \rho(k) = \frac{3k}{4\pi r_k^3}.
    \label{eq:nn_density}
\end{equation}
The threshold density is set to:
\begin{equation}
    \rho_{\rm thr} = (1 + \Delta_{\rm thr})\,\bar{\rho},
    \label{eq:crit_density}
\end{equation}
with $\Delta_{\rm thr} = -0.8$, consistent with the integrated density threshold
adopted by \sparkling{} and \popcorn{} (see \cref{tab:void_finders}), so that
$\rho_{\rm thr} = 0.2\,\bar{\rho}$. The threshold radius is defined as the
midpoint between the last neighbour for which $\rho(k) < \rho_{\rm thr}$ and
the first for which $\rho(k) \geq \rho_{\rm thr}$:
\begin{equation}
    R_{\rm thr} = \frac{r_{k^*} + r_{k^*+1}}{2},
\end{equation}
where $k^*$ is the index of the last neighbour satisfying $\rho(k) <
\rho_{\rm thr}$. Void centres for which the density profile did not cross
$\rho_{\rm thr}$ within the search are excluded as coreless objects,
consistent with \cref{subsec:the_void_as_a_collection_of_environments}.

%%%%%%%%%%%%%%%%%%%%%%%%%%%%%%%%%%%%%%%%%%%%%%%%%%%%%%%%%%%%%%%%%%%%%%%%%%%%
%%%%%%%%%%%%%%%%%%%%%%%%%%%%%%%%%%%%%%%%%%%%%%%%%%%%%%%%%%%%%%%%%%%%%%%%%%%%

\subsection*{The \zobov{} case and the shot noise criterion}

The \zobov{} finder requires separate consideration. The construction of
\zobovdelta{} from the \zobov{} catalogue --- by removing coreless centres and
reassigning void sizes to the integrated density range --- demonstrates that the
size assignment is itself a modifiable bias. The shot noise cut applied uniformly
to all finders, defined as the peak of the individual VSF, produces a
particularly severe selection for \zobov{} due to its anomalously extended size
distribution: a large fraction of small \zobov{} voids are discarded, removing
objects that other finders would retain.

This points to a broader methodological limitation. The shot noise threshold, as
currently defined, depends on the individual finder and its VSF, rather than on
the void catalogue in a finder-independent sense. Ideally, the resolution limit
should be derived from the framework itself: in the present case, since voids are
defined by their core region within an integrated density criterion, the
appropriate shot noise threshold should be anchored to a property that is
globally defined across all catalogues --- such as the integrated density
threshold \dthr{} --- rather than to the shape of the individual size
distribution. The question of what constitutes unresolved structure is
inseparable from the question of what constitutes a void under the chosen
definition; the inability of a given finder to resolve voids below a certain
size is a property of that finder, not of the catalogue. The development of a
universal resolution criterion within this framework is also left for future work.

%% ───────────────────────────────────────────────────────────────────────────
\section{Individual void profiles and entropy robustness analysis}
\label{sec:appendix_profiles}
%% ───────────────────────────────────────────────────────────────────────────
This appendix presents supplementary material that motivates and
validates the environment-based stacking framework of \cref{subsec:env_stacking}:
the individual void density profiles that reveal the full evolutionary diversity
within any radius bin, and the numerical robustness analysis of the characteristic
entropy scale $k_\mathrm{char}$.

\begin{figure}
    \centering
    \includegraphics[width=1.0\linewidth]{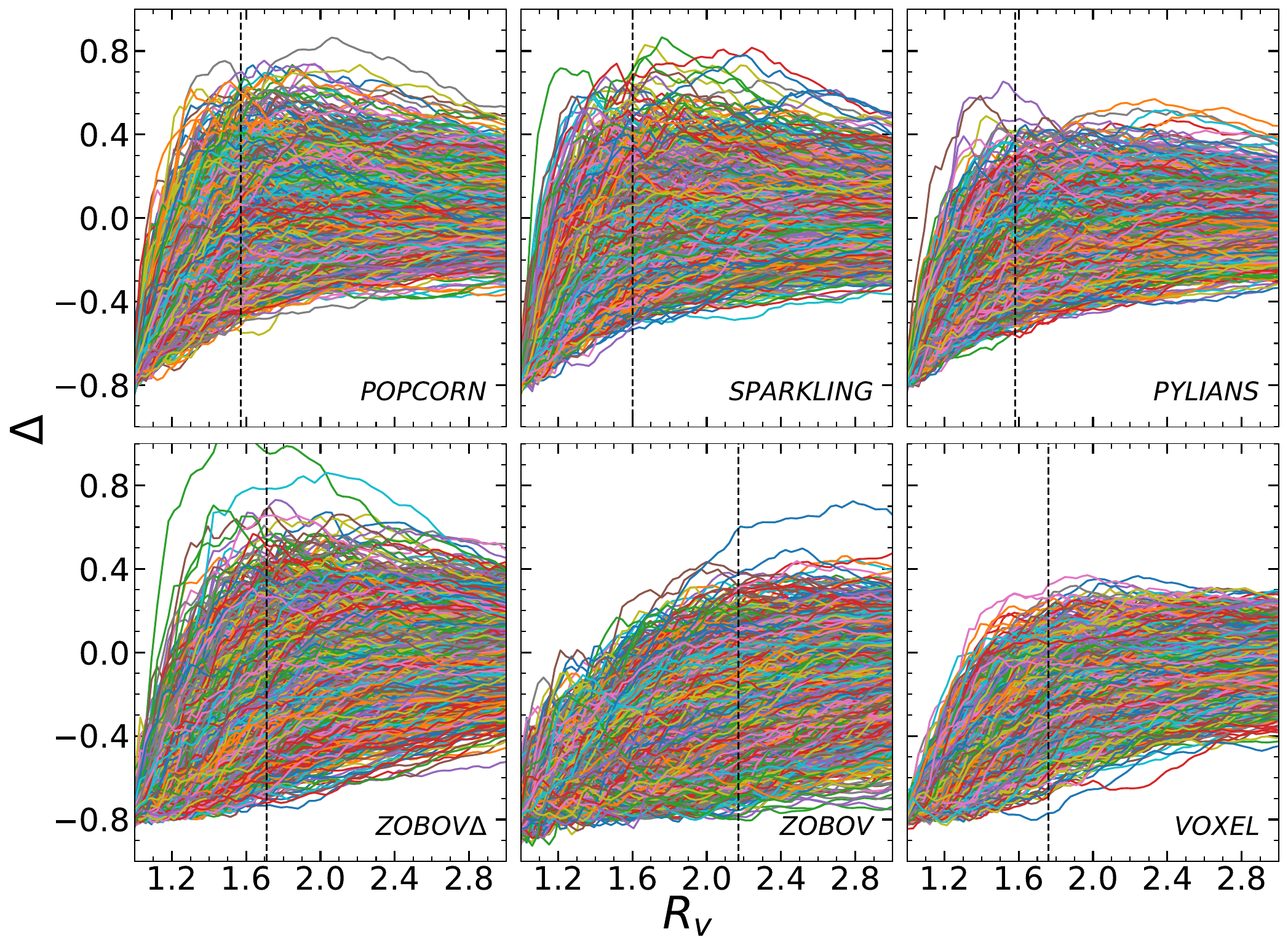}
    \caption{Individual integrated density profiles, normalised to $R_\Delta$,
for a random sample of 3000 voids per catalogue with no size selection applied.
Each panel reveals the full diversity of profile morphologies present in the
catalogue: profiles span a broad range of integrated density values, from
$\Delta \approx -0.8$ at the normalisation scale up to $\Delta \approx 0.5$,
with some finders occasionally producing overcompensated objects that exceed
this upper bound in a minority of cases.
Both the monotonically rising \viv{} behaviour and the overcompensating
\vic{} signature are present across all void finders without exception.
}
    \label{fig:info_evo}
\end{figure}

\cref{fig:info_evo} illustrates the
diversity of individual void profiles within
narrow radius bins. Two qualitatively distinct families emerge, consistent with the
\viv{}--\vic{} bimodality described in
 \cref{subsec:fundamental_void_physics_and_evolutionary_modes}. The \viv{} profiles
approach the universal density mean monotonically and asymptotically from negative
integrated density contrasts, reflecting the continued expansion of underdense
regions. Meanwhile, the \vic{} profiles, by contrast, approach the mean from positive \denv{}
values, and in several cases reach integrated density contrasts as high as
$\Delta \gtrsim 0.5$, a signature of the dense shells that develop around
collapsing voids. This broad dynamic range stands in sharp contrast to the limited
amplitude variation seen in the radially stacked profiles of
 \cref{subsec:classical_size_stacking}, where the averaging over evolutionary modes
suppresses these extremes, and underscores the discriminating power offered by
environment-based stacking.

As described in \cref{subsec:the_entropy_criterion_and_delta_env}, $H(k)$
is estimated from finite empirical samples via a histogram approximation
(\cref{eq:entropy}), which partitions the $\Delta$ axis into
discrete bins of width $b_w$. While the absolute value of $H$ does depend
on this choice---coarser bins reduce the number of accessible states and
compress the entropy scale---the location of the maximum may, in principle,
shift if the binning distorts the shape of the distribution at different
scales $k$, since wrong choices of bin-width can cause overestimation or
underestimation of the entropy \citep{watts2022shannon}. For the framework
to be physically meaningful, the position of the maximum $k_{\rm char}$
--- which determines $d_{\rm char}$ and therefore $\denv{}$ --- must remain
insensitive to the particular choice of $b_w$.

\begin{figure}
    \centering
    \includegraphics[width=1.0\linewidth]{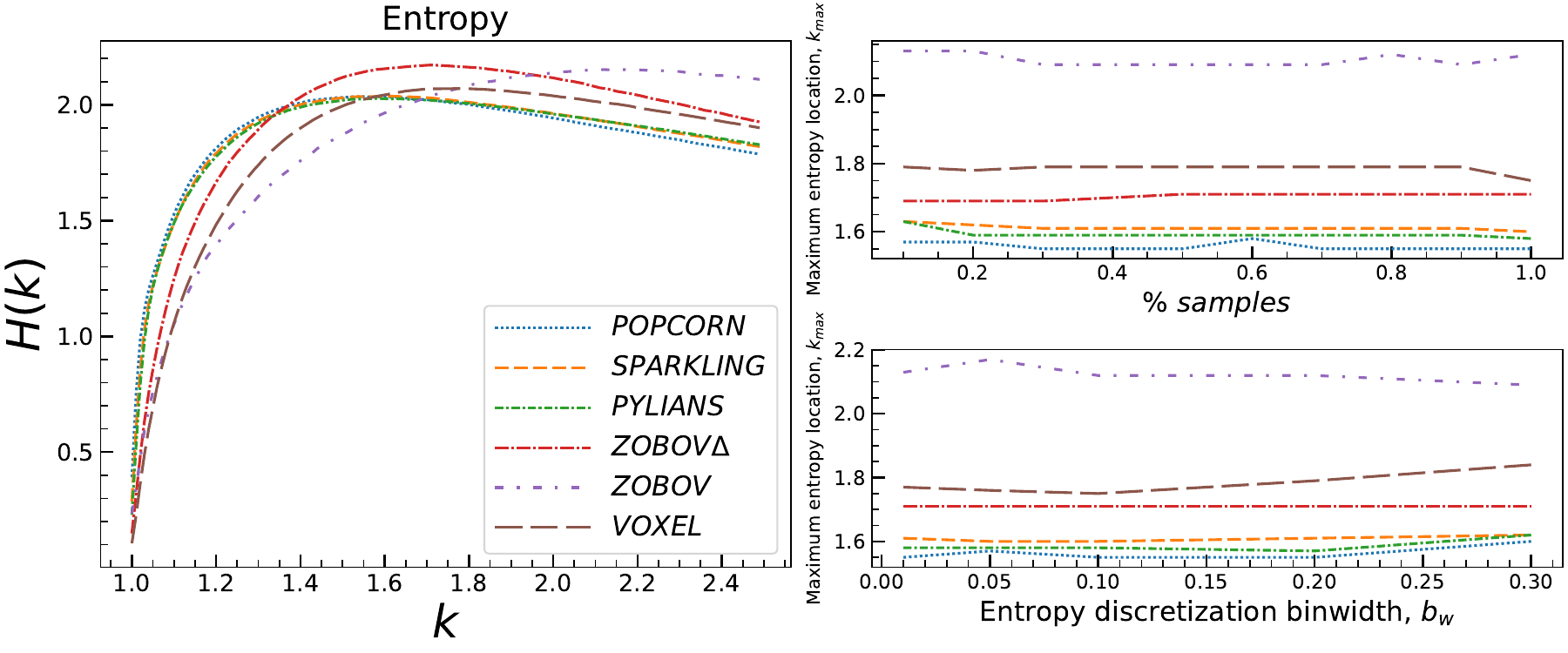}
    \caption{
    Left panel: Entropy curves using $R_{-0.8}$ for all the implemented void
    catalogues. All entropy curves start at a minimum, ideally zero (some curves
    do not attain this value due to profile interpolation). All entropy profiles
    attain a maximum and decay thereafter. Vertical dashed lines mark the
    position of the entropy maximum $k_{\rm char}$ for each catalogue.
    Right panel (top): Change of the entropy maximum location $k_{\max}$ as an
    increasing number of void samples is incorporated.
    Right panel (bottom): Variation of $k_{\max}$ as a function of the bin width
    used to discretise the continuous distribution.
    }
    \label{fig:entropy}
\end{figure}

We assess the numerical stability of $k_\mathrm{char}$ through two
complementary tests, both performed using voids drawn from 10 randomly
selected simulation realisations. First, we verify that $k_\mathrm{char}$
converges as an increasing number of void samples is incorporated
(\cref{fig:entropy}, right panel top). Second, we verify that the position
of the entropy maximum does not shift when $b_w$ is varied across
$\{0.01, 0.05, 0.1, 0.2, 0.3\}$ (\cref{fig:entropy}, right panel bottom).
In both cases, $k_{\rm char}$ remains stable across all tested
configurations, confirming that the characteristic scale is an intrinsic
property of the void ensemble and not an artefact of the discretisation.
The obtained values of $k_\mathrm{char}$, estimated from 10 simulation
realisations, can be found in the first column of \cref{tab:kchar}.

\Cref{tab:kchar} reports the definitive values of $k_\mathrm{char}$ obtained
from the complete void catalogues in both real and redshift space. These are the
values subsequently used to define $d_\mathrm{char}$ and to compute $\denv{}$
for every void finder throughout the analysis. We note that the values quoted
earlier in this section---derived from 10 randomly selected simulation
realisations---were intended solely to demonstrate the numerical convergence and
bin-width robustness of the estimator, and therefore constitute a reduced subset
of the full catalogue. The close agreement between those subset estimates and the
full-catalogue values in \cref{tab:kchar} further supports the stability of
$k_\mathrm{char}$ irrespective of sample size. A mild but systematic shift
towards slightly larger values is observed when moving from real to redshift
space across all void finders, consistent with the modifications introduced by
peculiar-velocity distortions, while the characteristic scale remains
well-defined in both regimes.

\begin{table}[h]
    \centering
    \small
    \caption{Characteristic entropy scale $k_\mathrm{char}$ for each void
    finder. The first column lists the values obtained from the convergence
    analysis (10 randomly selected simulation realisations), used to assess
    numerical robustness. The second and third columns report the definitive
    values estimated from the complete catalogues in real and redshift space,
    respectively, which were used to define $d_\mathrm{char}$ and compute
    $\denv{}$ throughout the analysis. Values are rounded to two decimal places.
    The bin width for the discretization employed is $b_w=0.1$.
    }
    \label{tab:kchar}
    \begin{tabular}{lccc}
        \hline\hline
        Void Finder
            & $k_\mathrm{char}^{\rm conv.}$
            & $k_\mathrm{char}^{\rm real}$
            & $k_\mathrm{char}^{\rm redshift}$ \\
        \hline
        \popcorn{}            & 1.55 & 1.55 & 1.60 \\
        \sparkling{}          & 1.61 & 1.59 & 1.63 \\
        \pylians{}            & 1.58 & 1.60 & 1.64 \\
        \zobovdelta{}         & 1.71 & 1.72 & 1.74 \\
        \zobov{}              & 2.13 & 2.17 & 2.20 \\
        \revolvervoxelvoxel{} & 1.77 & 1.76 & 1.79 \\
        \hline\hline
    \end{tabular}
\end{table}

\end{appendix}

%%%%%%%%%%%%%%%%%%%%%%%%%%%%%%%%%%%%%%%%%%%%%%%%%%%%%%%%%%%%%%
% END OF PAPER

\end{document}